\documentclass[10pt,twocolumn]{article}
\pdfoutput=1

\usepackage[T1]{fontenc}
\usepackage[utf8]{inputenc}
\usepackage{ifpdf}
\usepackage[letterpaper,top=0.78in,bottom=0.82in,left=0.68in,right=0.68in,columnsep=0.25in]{geometry}
\usepackage{amsmath,amssymb}
\usepackage{mathpazo}
\usepackage[scaled=0.90]{helvet}
\ifpdf
  \usepackage[varqu,varl,scaled=0.93]{inconsolata}
\fi
\usepackage{microtype}
\usepackage{graphicx}
\usepackage{booktabs}
\usepackage{tabularx}
\usepackage{multirow}
\usepackage{array}
\usepackage{float}
\usepackage{placeins}
\ifpdf
  \usepackage{needspace}
\else
  \newcommand{\needspace}[1]{}
\fi
\usepackage[table]{xcolor}
\usepackage{listings}
\usepackage{enumitem}
\ifpdf
  \usepackage[raggedright]{titlesec}
\fi
\usepackage[font=small,labelfont=bf,skip=5pt,hypcap=false]{caption}
\usepackage[numbers,sort&compress]{natbib}
\usepackage[colorlinks=true,linkcolor=darkblue,citecolor=darkblue,urlcolor=darkblue]{hyperref}

\definecolor{darkblue}{HTML}{1D4E78}
\definecolor{rulegray}{HTML}{CBD2D9}
\definecolor{absbg}{HTML}{F8FAFC}
\definecolor{codebg}{HTML}{F6F8FA}
\definecolor{codeframe}{HTML}{D0D7DE}
\definecolor{codecomment}{HTML}{57606A}
\definecolor{codekw}{HTML}{9E3321}

\ifpdf
  \titlespacing*{\section}{0pt}{2.1ex plus 0.4ex minus 0.2ex}{0.9ex plus 0.2ex}
  \titlespacing*{\subsection}{0pt}{1.6ex plus 0.3ex minus 0.2ex}{0.6ex plus 0.1ex}
  \titlespacing*{\subsubsection}{0pt}{1.2ex plus 0.2ex minus 0.1ex}{0.4ex}
  \let\oldsection\section
  \renewcommand{\section}{\needspace{9\baselineskip}\oldsection}
\else
  \title{Blaze: Portable ML Compilation From Plain Loops for Humans and Agents}
  \author{Manjeet Singh \\ \texttt{maderix@byteinfer.ai}}
  \date{}
\fi

\setlist[itemize]{leftmargin=1.35em,itemsep=2pt,topsep=3pt,parsep=0pt}
\setlist[enumerate]{leftmargin=1.5em,itemsep=2pt,topsep=3pt,parsep=0pt}

\newcommand{\code}[1]{\relax\ifmmode\text{\upshape\texttt{#1}}\else{\upshape\texttt{#1}}\fi}
\newcolumntype{Y}{>{\raggedright\arraybackslash}X}

\lstdefinestyle{blazestyle}{
  basicstyle=\ttfamily\footnotesize,
  lineskip=0.5pt,
  backgroundcolor=\color{codebg},
  frame=single,
  rulecolor=\color{codeframe},
  framesep=4pt,
  xleftmargin=4pt,
  xrightmargin=4pt,
  aboveskip=5pt,
  belowskip=5pt,
  columns=fullflexible,
  keepspaces=true,
  breaklines=true,
  breakatwhitespace=true,
  showstringspaces=false,
  commentstyle=\color{codecomment},
  keywordstyle=\color{codekw}\bfseries,
  morecomment=[l]{//},
  morecomment=[l]{\#},
  morekeywords={const,fn,var,for,in,sum,as,schedule,where,bounds,return}
}
\hypersetup{
  pdftitle={Blaze: Portable ML Compilation From Plain Loops for Humans and Agents},
  pdfauthor={Manjeet Singh}
}

\begin{document}

\ifpdf
\twocolumn[{%
\begin{@twocolumnfalse}
  \begin{center}
    \vspace*{-4pt}
    {\fontsize{14.8}{18.2}\selectfont\bfseries Blaze: Portable ML Compilation From Plain Loops\\[1.5pt]for Humans and Agents\par}
    \vspace{7pt}
    {\normalsize\bfseries Manjeet Singh}\\[1.5pt]
    {\small\texttt{maderix@byteinfer.ai}}
    \vspace{9pt}

    {\setlength{\fboxsep}{8pt}\setlength{\fboxrule}{0.5pt}%
    \fcolorbox{codeframe}{absbg}{%
      \parbox{0.94\textwidth}{%
        {\small\linespread{1.05}\selectfont
        \noindent\textbf{Abstract.}\enspace
        Machine learning operators are simple mathematical loops, yet fast execution depends on hardware-specific memory hierarchies, matrix instructions, and thread synchronization. Existing kernel languages mix these hardware details directly into operator source code: changing a tile size forces coordinated edits across pointer math, shared-memory swizzles, and barriers, leaving memory safety and backward passes unverified and locked to a single vendor.\par
        \vspace{3.5pt}
        \noindent We present \textbf{Blaze}, a typed loop language (\code{.blz}), declarative schedule language (\textbf{Lum}, \code{.lum}), and MLIR compiler targeting six native backends: NVIDIA CUDA/PTX, AMD ROCm/HSACO, Apple Metal, Arm SME, x86-64/NEON CPUs, and the Apple Neural Engine (ANE). Blaze lowers plain scalar loops over typed views and a 23-format quantization registry into one hardware-neutral tile program (\code{blaze\_tile.program}), differentiating loops ahead of fusion (\code{-{}-autodiff}) and scheduling execution pipelines (\code{blaze\_tile.pipeline}) from probed hardware tables. Four verification stages guard compilation and execution (checkpoint header checks via \code{verify-spec}, 22 hash-anchored Lean~4 compiler theorems, per-compile Z3 and IR checks via \code{-{}-verify}, and dual-emitted \code{float64} shadow runs), producing standalone C-ABI shared libraries with \code{@graph} capture and replay.\par
        \vspace{3.5pt}
        \noindent Across NVIDIA Blackwell and Ada GPUs, AMD Instinct MI350X, Apple Silicon, and x86-64 CPUs with zero vendor math libraries linked, Blaze matches or outperforms specialized inference engines, \code{torch.compile} (TorchInductor), and on-device training frameworks, while enabling live C++17 online speculative draft training and compact, safe schedule search for coding agents.\par}%
      }%
    }}
    \vspace{10pt}
  \end{center}
\end{@twocolumnfalse}
}]
\else
\maketitle
\begin{abstract}
Machine learning operators are simple mathematical loops, yet fast execution depends on hardware-specific memory hierarchies, matrix instructions, and thread synchronization. Existing kernel languages mix these hardware details directly into operator source code: changing a tile size forces coordinated edits across pointer math, shared-memory swizzles, and barriers, leaving memory safety and backward passes unverified and locked to a single vendor.

We present \textbf{Blaze}, a typed loop language (\code{.blz}), declarative schedule language (\textbf{Lum}, \code{.lum}), and MLIR compiler targeting six native backends: NVIDIA CUDA/PTX, AMD ROCm/HSACO, Apple Metal, Arm SME, x86-64/NEON CPUs, and the Apple Neural Engine (ANE). Blaze lowers plain scalar loops over typed views and a 23-format quantization registry into one hardware-neutral tile program (\code{blaze\_tile.program}), differentiating loops ahead of fusion (\code{-{}-autodiff}) and scheduling execution pipelines (\code{blaze\_tile.pipeline}) from probed hardware tables. Four verification stages guard compilation and execution (checkpoint header checks via \code{verify-spec}, 22 hash-anchored Lean~4 compiler theorems, per-compile Z3 and IR checks via \code{-{}-verify}, and dual-emitted \code{float64} shadow runs), producing standalone C-ABI shared libraries with \code{@graph} capture and replay.

Across NVIDIA Blackwell and Ada GPUs, AMD Instinct MI350X, Apple Silicon, and x86-64 CPUs with zero vendor math libraries linked, Blaze matches or outperforms specialized inference engines, \code{torch.compile} (TorchInductor), and on-device training frameworks, while enabling live C++17 online speculative draft training and compact, safe schedule search for coding agents.
\end{abstract}
\fi

\section{System Overview}
\label{sec:overview}

Running machine learning models efficiently across different chips forces engineers and coding agents to wrestle with four problems that traditional kernel libraries and GPU tile DSLs~\cite{tillet2019triton,spector2025thunderkittens,wang2026tilelang,nvidia2025cutile} tie together:

\begin{itemize}
  \item \textbf{Operator fusion vs.\ hardware portability.} Calling separate vendor library ops writes intermediate tensors out to off-chip DRAM~\cite{dao2022flashattention}, while hand-fused kernels hardcode one chip's warp size, shared-memory layout, and matrix instructions into the math.
  \item \textbf{Silent memory and precision bugs.} Sub-byte block overruns, 32-bit byte-offset wraparound past $4\,\text{GiB}$, mismatched checkpoint headers, and wrong warp-width reductions return finite numbers with degraded accuracy instead of crashing loudly.
  \item \textbf{Separate forward and backward codebases.} Hand-tuned inference kernels lack automatic derivatives, preventing shared fusion or live weight updates inside deployed C++ servers.
  \item \textbf{Runtime lock-in vs.\ launch overhead.} Launching hundreds of small kernels adds microsecond driver gaps, whereas monolithic graph runtimes~\cite{chen2018tvm,cheng2026mpk} take over memory allocation, streams, and KV-cache layout from the host application.
\end{itemize}

\begin{figure*}[t]
  \centering
  \includegraphics[width=\textwidth]{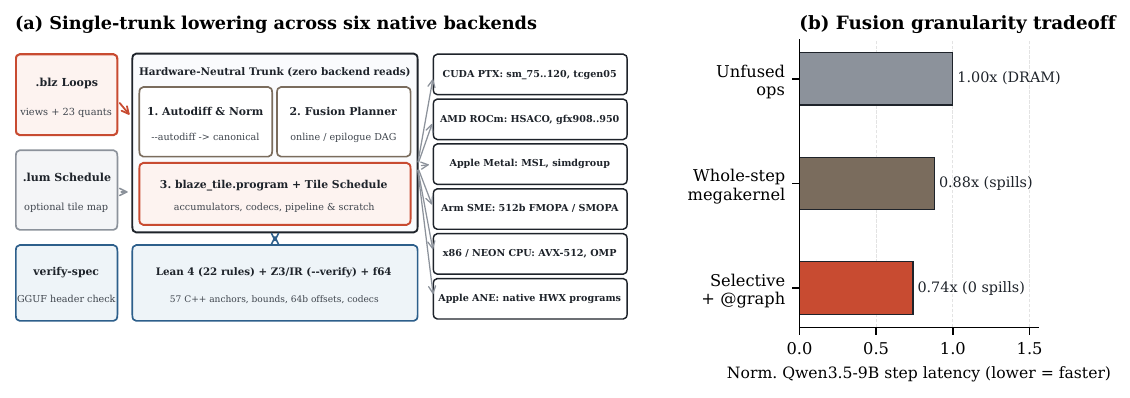}
  \caption{(a) Single-trunk Blaze compilation pipeline: \code{.blz} loops lower through pre-fusion \code{-{}-autodiff}, loop normalization, target-independent fusion planning, and \code{blaze\_tile.program} synthesis before \code{.lum} and probed hardware tables schedule \code{blaze\_tile.pipeline} for six native backends under four verification stages. (b) Normalized Qwen3.5-9B decode latency across fusion granularities: register-bounded fusion paired with \code{@graph} replay avoids both unfused DRAM traffic and whole-step megakernel register spills.}
  \label{fig:arch}
\end{figure*}

Building on algorithm--schedule separation~\cite{ragankelley2013halide,chen2018tvm,ikarashi2025exo2} and MLIR~\cite{lattner2021mlir}, Blaze factors compilation around one hardware-neutral tile program into four subsystems (Figure~\ref{fig:arch}a):

\begin{enumerate}
  \item \textbf{Plain Loops, Tile Synthesis, and Lum (Section~\ref{sec:lang}).} Operators are written once as scalar loops over \code{view()} tensors and 23 declarative \code{quant<F>} formats, lowering to a shared \code{blaze\_tile.program} before any backend runs; \code{.lum} schedules control tiling, staging, and thread mapping (\code{blaze\_tile.pipeline}) with byte-identical round-trip emission.
  \item \textbf{Four-Stage Verification (Section~\ref{sec:verify}).} Correctness is checked at checkpoint headers (\code{verify-spec}), compiler bit-manipulation and rewrite rules (22 Lean~4 theorems hash-anchored to C++ code), scheduled tile IR (Z3 and structural checks via \code{-{}-verify}), and live runtime inputs (\code{float64} Golden Shadow).
  \item \textbf{Pre-Fusion Loop Autodiff (Section~\ref{sec:autodiff}).} Passing \code{-{}-autodiff} differentiates \code{@differentiable} loop nests \emph{before} fusion and scheduling~\cite{moses2020enzyme,paszke2021dex}, so backward kernels inherit online fusion, verification, and C-ABI emission across all six backends.
  \item \textbf{Zero-Dependency ABI and \code{@graph} Replay (Section~\ref{sec:abi}).} Modules compile to standalone \code{.so}/\code{.dylib} libraries behind a ${\sim}50$-line C header (\code{blaze/host.h}) with validated CUDA Graph, HIP Graph, and Metal command-buffer capture and replay.
\end{enumerate}

Section~\ref{sec:eval} evaluates Blaze across datacenter and edge hardware; Section~\ref{sec:related} covers current limitations and related systems; Section~\ref{sec:conclusion} summarizes key conclusions and next steps for opening sub-wave kernel geometry in \code{.lum}.

\section{Plain Loops, Neutral Tile IR, and Lum}
\label{sec:lang}

Blaze separates \emph{what} an operator computes from \emph{how} each chip runs it. Every workload, including composite operators outside fixed vendor libraries such as adaptive normalizations, Sinkhorn optimal transport, sparse CSR message passing, and state-space recurrences~\cite{yang2025gateddeltanet}, lowers through one shared pipeline:
{\small
\begin{align*}
  \code{.blz} &\to \code{blaze.loop\_nest} \to \code{FusionGraph} \\
              &\to \code{blaze\_tile.program} \to \code{blaze\_tile.pipeline} \to \text{ISA.}
\end{align*}}%
No compiler pass before \code{blaze-tile-schedule} queries the target backend, so one \code{.blz} file produces the exact same \code{blaze\_tile.program} on all six hardware targets.

\subsection{Loops Over Views and Declarative Quantization}

A \code{.blz} kernel writes plain scalar arithmetic over multidimensional \code{view()} slices of flat memory arrays. Thread IDs, warp shuffles, shared-memory pointers, and hardware intrinsics never appear in \code{.blz} source (Listing~\ref{lst:gemm}).

\begin{figure}[tbp]
\begin{lstlisting}
const N = 4096;
const K = 4096;

fn kernel_main(bf16[] lhs, bf16[] rhs, f32[] out, i64 tokens) {
  var A = view(lhs, [tokens, K]);
  var B = view(rhs, [K, N]);
  var C = view(out, [tokens, N]);

  for row in 0..tokens, col in 0..N { C[row, col] = 0.0; }
  for row in 0..tokens, col in 0..N, k in 0..K {
    C[row, col] += (A[row, k] as f32) * (B[k, col] as f32);
  }
}
\end{lstlisting}
\vspace{-4pt}
\captionof{lstlisting}{BF16 matrix multiplication in \code{.blz} with runtime batch size \code{tokens} and explicit \code{f32} accumulation.}
\label{lst:gemm}
\end{figure}

\paragraph{Loop normalization (\code{blaze.loop\_nest}).}
The frontend lowers each range loop over views into a \code{blaze.loop\_nest} recording its loop bounds $\mathbf{N} = (N_0, \dots, N_{d-1})$ (constants or runtime SSA parameters like \code{tokens}), affine array access maps, and a hash-consed scalar expression tree (\code{RegionTerm}). A loop axis is marked \emph{parallel} when each iteration writes to a distinct output element, and as a \emph{reduction} axis (with associative operator $+$, $\max$, or $\min$) when iterations accumulate into a shared output location. Before fusion, \code{blaze-normalize-nests} rewrites common surface variations (folding zero/identity initialization loops into consumers, simplifying bounded \code{div}/\code{rem} index math, splitting range-guarded loops, and hoisting safe conditional reads) into one canonical loop form.

\paragraph{23-format quantization registry and \code{blaze\_tile.codec}.}
Quantized buffers use typed declarations such as \code{quant<gguf.q4k>[]} backed by a single constexpr 23-format table (Table~\ref{tab:app_quant_registry}, Appendix~\ref{app:hw}). Each table row specifies block element count, byte size, memory layout (e.g., splitting odd 17-byte \code{MXFP4} blocks into aligned scale and data planes via \code{PlaneSplit}), scale encoding, and bit-packing format. From that row alone, \code{buildCodecOp} generates an inline \code{blaze\_tile.codec} op with two target-neutral regions: (1)~a per-block \emph{setup} region that unpacks block scales and offsets (such as packed 6-bit \code{K6Bit} headers or \code{E8M0}/\code{UE4M3} exponents), and (2)~a word-level \emph{step} region (\code{buildCodecWordStep}) that unpacks sub-byte values four lanes at a time using 32-bit SWAR bit math or verified 16-entry lookup tables (\code{CodecWordLut16}). Every backend renders \code{blaze\_tile.codec} using its own integer/SIMD instructions without per-format backend code paths.

\subsection{Fusion Planning and \code{blaze\_tile.program}}

Within each function, Blaze builds a dataflow \code{FusionGraph} connecting producer writes to consumer reads across normalized loop nests, marking non-escaping \code{@scratch} arrays as temporary intermediates that can be kept on chip.

\begin{figure*}[t]
\begin{minipage}[t]{0.488\textwidth}
\textbf{\footnotesize (a) Four-stage mathematical attention in \code{.blz}:}
\begin{lstlisting}
const S = 512; const D = 128;
fn kernel_main(bf16[] q, bf16[] k, bf16[] v,
    @scratch f32[] scores, @scratch f32[] row_max,
    @scratch f32[] row_sum, f32[] out, f32 scale) {
  var Q = view(q, [S, D]); var K = view(k, [S, D]);
  var V = view(v, [S, D]); var P = view(scores, [S, S]);
  var O = view(out, [S, D]);

  for i in 0..S, j in 0..S {
    P[i, j] = sum(d in 0..D) (Q[i, d] as f32) * (K[j, d] as f32);
  }
  for i in 0..S, j in 0..S { P[i, j] = P[i, j] * scale; }
  for i in 0..S { row_max[i] = -3.4028235e38; }
  for i in 0..S, j in 0..S { row_max[i] = max(row_max[i], P[i, j]); }
  for i in 0..S { row_sum[i] = 0.0; }
  for i in 0..S, j in 0..S { P[i, j] = exp(P[i, j] - row_max[i]); }
  for i in 0..S, j in 0..S { row_sum[i] += P[i, j]; }
  for i in 0..S, d in 0..D {
    O[i, d] = sum(j in 0..S) P[i, j] * (V[j, d] as f32);
  }
  for i in 0..S, d in 0..D { O[i, d] = O[i, d] / row_sum[i]; }
}
\end{lstlisting}
\end{minipage}\hfill
\begin{minipage}[t]{0.488\textwidth}
\textbf{\footnotesize (b) Synthesized hardware-neutral \code{blaze\_tile.program}:}
\begin{lstlisting}
blaze_tile.program scalars(%scale : f32)
  accumulators = [row_max(law=max), row_sum(law=sum),
    output(law=weighted_sum, rescale=exp_diff, trigger="row_max")] {
  blaze_tile.load Q -> %tileQ
  blaze_tile.accum_init
  blaze_tile.repeat {
    blaze_tile.load K -> %tileK
    blaze_tile.mma %tileQ, %tileK^T -> %accQK
    blaze_tile.acc_to_tile %accQK -> %tileScore
    blaze_tile.apply %tileScore { yield self * %scale }
    blaze_tile.online_update %tileScore -> %tileProb
    blaze_tile.rescale %rescale, %tileOut
    blaze_tile.load V -> %tileV
    blaze_tile.mma %tileProb, %tileV -> %accPV
    blaze_tile.acc_add %accPV -> %tileOut
  }
  blaze_tile.store_normalized %tileOut -> out
}
\end{lstlisting}
\end{minipage}
\vspace{-4pt}
\captionof{lstlisting}{Seven sequential attention loops over an $O(S^2)$ \code{@scratch} score matrix fold into one single-pass \code{blaze\_tile.program}.}
\label{lst:fa}
\end{figure*}

\paragraph{Role-typed tiles and single-pass online reductions.}
Instead of baking hardware tile sizes or warp widths into IR types, \code{blaze\_tile.program} labels tile dimensions only by their \emph{axis role} (\code{Parallel}, \code{Repeat}, \code{Depth}) across a 21-op tile vocabulary (\code{load}, \code{mma}, \code{apply}, \code{reduce}, \code{scan}, \code{stencil}, \code{fork}/\code{join}, \code{online\_update}, \code{rescale}, \code{store\_normalized}). When several loops sweep over a shared reduction axis $j$ through a temporary \code{@scratch} matrix $P[i, j]$ (as in Listing~\ref{lst:fa}a), the stage composer checks whether the downstream sums can be rescaled on the fly in a single pass~\cite{dao2022flashattention,zadouri2026flashattention4}. Whenever a new tile advances the running row maximum $m_i^{(t)} = \max(m_i^{(t-1)}, \tilde{m}_i)$, Blaze rescales the running denominator and output accumulators by $\alpha_i = \exp(m_i^{(t-1)} - m_i^{(t)}) \in (0, 1]$:
\[
  \ell_i^{(t)} = \alpha_i \ell_i^{(t-1)} + \textstyle\sum_j e^{P_{i,j} - m_i^{(t)}}, \quad
  O_i^{(t)} = \alpha_i O_i^{(t-1)} + \tilde{P}_i V^{(t)},
\]
folding all seven loops into one \code{blaze\_tile.repeat} body (Listing~\ref{lst:fa}b) with zero DRAM allocation for $P$.

\paragraph{Register-bounded fusion vs.\ megakernels.}
Fusion saves DRAM bandwidth only while the combined kernel fits in on-chip registers and shared memory. For each candidate fused group $G'$, \code{FusionCostModel} estimates shared-memory usage $B_{\text{smem}}(G')$ and peak register count $R_{\text{regs}}(G')$ against probed device limits (Table~\ref{tab:app_hw}). Fusing an entire multi-layer Qwen3.5-9B decode step into one persistent megakernel~\cite{cheng2026mpk} overflows per-thread registers on mixed quantized blocks, causing local-memory spills and grid-wide barriers that slow Qwen3.5-9B decode by ${\sim}15\%$ (Figure~\ref{fig:arch}b). Blaze stops fusing when register or occupancy limits are reached, using \code{@graph} replay (Section~\ref{sec:abi}) to remove launch overhead between kernels.

\subsection{Lum Schedules and \code{blaze\_tile.pipeline}}

\code{blaze-tile-schedule} is the single pass that maps a \code{blaze\_tile.program} onto target hardware, emitting a \code{blaze\_tile.pipeline} that specifies block and register tile sizes, runtime \code{tile\_ladder} thresholds (picking different tiles for decode vs.\ batched prefill at launch), $S$-stage ring buffers, typed synchronization waits (\code{cp.async.wait\_group}, full barriers, async-compute waits, or producer/consumer channels), and shared-memory bank swizzles.

Every schedule knob is declared once in an X-macro table (\code{ScheduleMirror.h}) that generates the C++ struct, the \code{.lum} parser, and the \code{blaze -{}-emit schedule} printer together (Listing~\ref{lst:lum}); adding an unmirrored C++ tuning field fails a compile-time \code{static\_assert}. Compiling with default heuristics, dumping the schedule with \code{-{}-emit schedule}, and recompiling with \code{-{}-schedule} therefore produces a \emph{byte-identical} binary, while illegal user overrides fail cleanly with error \code{E0509}. Thin backend renderers then print the scheduled pipeline as Ada warp \code{mma.sync} or Blackwell \code{tcgen05.mma}+TMEM (PTX), 64-lane CDNA4 MFMA (HSACO), simdgroup MMA (Metal), ZA outer products (Arm SME), AVX-512/NEON instructions, or ANE HWX programs.

\begin{figure}[tbp]
\begin{lstlisting}
schedule kernel_main_C_loop_nest_from_A_s0(blaze.loop_nest)
    for "kernel_main" where bounds = [*, 4096, 4096] {
  gpu_target "m4"
  backend "metal"
  tile [64, 64, 16]       // candidates: [32,64,32]..[128,128,64]
  register_tile [32, 32]  // candidates: [8,8] [8,32] [32,8] [32,32]
  leaf "dense_tiled"      // candidates: "program" "dense_tiled"
}
\end{lstlisting}
\vspace{-4pt}
\captionof{lstlisting}{External \code{.lum} schedule emitted by \code{blaze -{}-emit schedule} alongside legal hardware candidates.}
\label{lst:lum}
\end{figure}

\begin{figure*}[t]
  \centering
  \includegraphics[width=\textwidth]{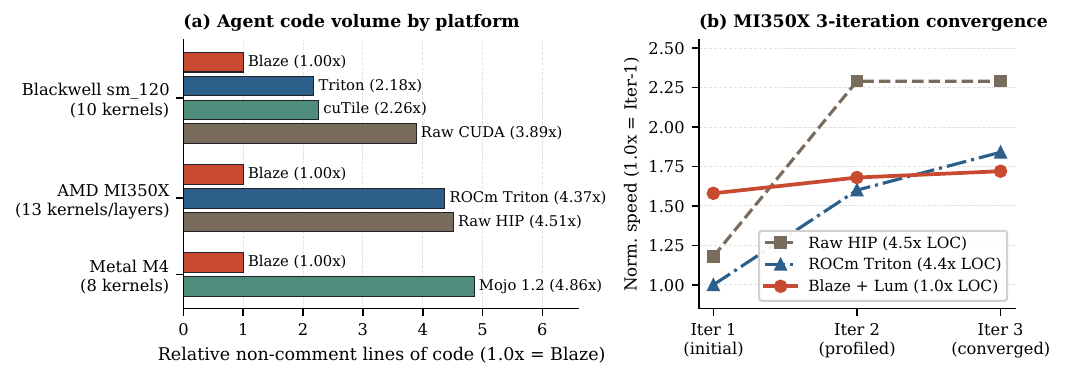}
  \caption{Clean-room coding-agent evaluation across hardware backends (per-kernel data in Tables~\ref{tab:app_agent_sm120}--\ref{tab:app_agent_apple_dc}, Appendix~\ref{app:agentic}). (a) Non-comment lines of code normalized to Blaze ($1.0\times$). (b) Normalized throughput across three profiling rounds on full MI350X decode layers ($1.00\times =$ iteration-1 ROCm Triton).}
  \label{fig:agent}
\end{figure*}

\subsection{Schedule Search for Coding Agents}
\label{sec:agents}

When coding agents write raw CUDA, HIP, or Triton~\cite{ouyang2025kernelbench}, changing a tile size requires matching edits across loop bounds, pointer strides, shared-memory padding, and lane masks, which frequently introduces silent boundary bugs while locking code to one GPU vendor. Because \code{.lum} is separate from \code{.blz}, a tuning agent can modify \code{.lum} freely without any risk of altering the operator's math: (1)~\code{-{}-emit report} flags memory- vs.\ compute-bound stages and register pressure; (2)~\code{-{}-emit schedule} lists legal \code{.lum} candidates; (3)~\code{-{}-verify} blocks out-of-bounds or barrier bugs at compile time; and (4)~\code{blaze tune} / \code{-{}-verify-golden} benchmarks candidates under \code{float64} reference checks.

Across six hardware platforms (Figure~\ref{fig:agent}, Appendix~\ref{app:agentic}), agents write $1.6\times$--$4.9\times$ less code in Blaze and achieve strong Iteration-1 speed with zero register spills. Multi-round tuning on MI350X (Figure~\ref{fig:agent}b) also highlights an important current ceiling: because \code{.lum} controls outer tiles and pipeline depth while intra-tile lane layouts and irregular prefetching stay fixed inside backend emitters, raw HIP and Triton agents overtake Blaze by Iteration~3 on irregular gather and scan kernels (Sections~\ref{sec:related} and~\ref{sec:conclusion}).

\section{Four-Stage Verification}
\label{sec:verify}

Funneling all six backends through \code{blaze\_tile.program} and \code{blaze\_tile.pipeline} lets Blaze catch silent ML systems bugs across four progressive stages, checking each failure mode as early as possible (Table~\ref{tab:verify_taxonomy}).

\begin{table*}[t]
  \centering
  \caption{Four-stage verification pipeline and the seven per-compile \code{-{}-verify} / \code{-{}-verify-cert} checks run on scheduled tile and pipeline IR.}
  \label{tab:verify_taxonomy}
  \footnotesize
  \renewcommand{\arraystretch}{1.16}
  \setlength{\tabcolsep}{4.8pt}
  \begin{tabularx}{\textwidth}{@{}l l l Y@{}}
    \toprule
    \textbf{Stage / Check ID} & \textbf{Method} & \textbf{Boundary} & \textbf{Property Checked} \\
    \midrule
    Stage 1: \code{blaze verify-spec} & Static header check & Pre-compile (\code{.blz} $\leftrightarrow$ \code{.gguf}) & Tensor shapes, per-tensor \code{quant<F>} formats, rotary pairing (adjacent vs.\ NeoX split-half), norm $\epsilon$ bounds, and \code{static\_assert(offsetof)} loader struct layouts \\
    Stage 2: \code{BlazeProofs} (Lean~4) & 22 offline theorems & Compiler C++ trunk (57 anchors) & Bit-exact \code{bv\_decide} sub-byte/SWAR codec unpacking (10), tile/wave/ring/XOR-swizzle bijections (7), loop-normalization rewrites (3), and \code{safeMax}/\code{splitK} algebra (2) \\
    \midrule
    Stage 3a: \code{TV-BOUNDS} & \code{z3\_smt} (\code{PROVED}) & Per-compile \code{blaze\_tile} IR & $\mathcal{D}(\mathbf{i}) \land P_{\text{host}} \land \neg(0 \le e(\mathbf{i}) < \text{len}(B)) = \text{UNSAT}$ for every array read/write under loop bounds $\mathcal{D}$ and host size contracts $P_{\text{host}}$ \\
    Stage 3b: \code{TV-ADDR-WIDTH} & \code{z3\_smt} (\code{PROVED}) & Per-compile \code{blaze\_tile} IR & \code{BitVec 64} byte-offset evaluation proves zero 32-bit signed integer wraparound when activations or KV caches exceed $4\,\text{GiB}$ ($2^{32}$ bytes) \\
    Stage 3c: \code{TV-CODEC} & \code{z3\_smt} (\code{PROVED}) & Per-compile \code{blaze\_tile.codec} & Packed block walk and SWAR word-step visit every block element once with aligned vector loads (floating-point ops modeled uninterpreted) \\
    Stage 3d: \code{TV-PIPELINE} & \code{structural\_check} & Per-compile \code{blaze\_tile.pipeline} & $S$-stage ring-buffer slot non-aliasing, valid \code{wait\_group(S-2)} drain counts, and deadlock-free producer/consumer channel pairs \\
    Stage 3e: \code{TV-SCRATCH} & \code{structural\_check} & Per-compile \code{@scratch} arena & Concurrently live temporary buffers occupy non-overlapping byte intervals $[o_u, o_u + b_u)$ inside the packed scratch arena \\
    Stage 3f: \code{TV-PREPACK} & \code{structural\_check} & Per-compile prepack launches & Hoisted \code{int8} activation prepack kernels match consumer tile shapes, strides, and barrier placement \\
    Stage 3g: \code{TV-FINITE} & \code{structural\_check} & Per-compile online reductions & Every \code{exp\_diff} online-softmax update guards running maxima with \code{safe\_max} so all-masked $-\infty$ tiles cannot produce $(-\infty)-(-\infty) = \code{NaN}$ \\
    \midrule
    Stage 4: \code{-{}-verify-golden} & Live \code{float64} shadow & Compiled binary (\code{BLAZE\_GOLDEN=1}) & Dual-emitted scalar \code{f64} reference runs on live inputs alongside the target kernel, checking relative-$L_2$ and ULP error on final machine code \\
    \bottomrule
  \end{tabularx}
\end{table*}

\subsection{Stage 1: Checkpoint Header Checks (\code{verify-spec})}

Mismatches between model code and checkpoint metadata (such as declaring \code{Q4\_K} weights when a \code{.gguf} file stores 21 tensors in \code{Q6\_K}, or pairing adjacent rotary dimensions $(2p, 2p+1)$ when the checkpoint expects split-half NeoX pairs $(p, p + d_{\text{rot}}/2)$) compile without error and silently corrupt outputs. \code{blaze verify-spec} memory-maps only the \code{.gguf} header directory (finishing in $20$--$47\,\text{ms}$ without loading weights) and checks tensor dimensions, per-tensor \code{quant<F>} tags, rotary layout, normalization $\epsilon$ constants, pre-negated state-space decay tensors, and decode/prefill signature agreement against the \code{.blz} source.

\begin{figure*}[t]
  \centering
  \includegraphics[width=\textwidth]{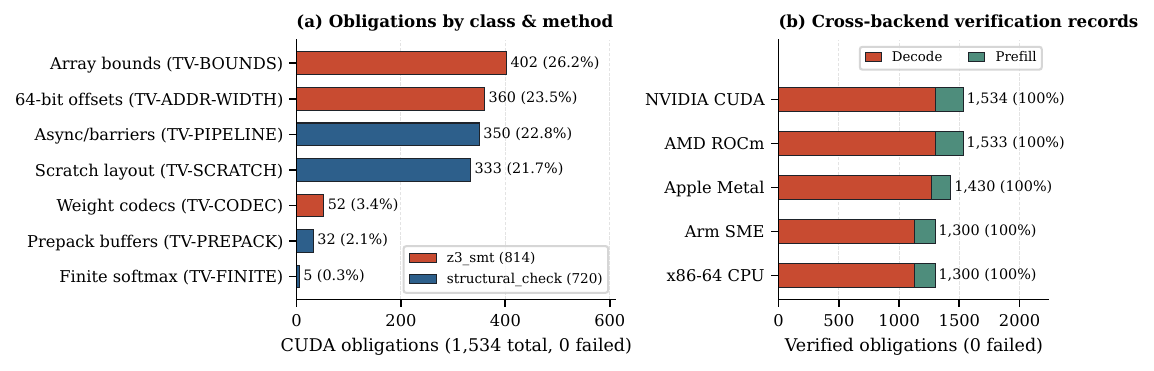}
  \caption{Per-compile verification census on Qwen3.5-9B decode and prefill (\code{-{}-verify-cert}, Z3~4.15.4; Table~\ref{tab:lean_catalog}, Appendix~\ref{app:verify}). (a) Split of 1,534 CUDA checks between symbolic Z3 SMT proofs (\code{z3\_smt}: 814) and direct IR checks (\code{structural\_check}: 720). (b) Verified totals across the five backends admitting \code{Q4\_K\_M} projections ($7{,}097$ checks, $0$ failures).}
  \label{fig:verify}
\end{figure*}

\subsection{Stages 2 \& 3: Lean~4 Compiler Proofs and Per-Compile \code{-{}-verify}}

Because neither humans nor coding agents write raw pointer math, SWAR bit masks, or shared-memory bank swizzles in \code{.blz} or \code{.lum}, verifying the compiler's shared lowering rules protects every kernel built through the trunk. Blaze pairs offline mechanized theorems for general compiler rules~\cite{liu2022verified} with per-compile checks on each scheduled kernel~\cite{lopes2021alive2}:

\paragraph{Hash-anchored Lean~4 theorems.}
\code{lean/BlazeProofs/} proves 22 compiler rules in Lean~4.36.0~\cite{moura2021lean4} with zero external packages, zero \code{sorry} placeholders, and zero custom axioms (Table~\ref{tab:lean_catalog}, Appendix~\ref{app:verify}). Sub-byte bit-unpacking codecs are proved bit-exact over 32/64-bit machine words via \code{bv\_decide} (including unconstrained neighbor words to prove tail reads cannot leak out-of-bounds bits), while tile-geometry bijections, loop-normalization rewrites, and \code{safeMax} rescaling rules are proved for arbitrary grid sizes and $2^p$-lane wave widths. To keep C++ code synchronized with these proofs, 57 formula blocks in the C++ compiler are marked with \code{// @lean-proved(<RULE\_ID>)}; CI hashes each block's normalized tokens against \code{proof\_anchors.json} and blocks any C++ change that drifts from its Lean theorem. Writing and auditing these 57 anchors caught seven real C++ compiler bugs (Table~\ref{tab:formal_bugs}, Appendix~\ref{app:verify}).

\paragraph{Splitting Z3 proofs from structural IR checks.}
Passing \code{-{}-verify} runs \code{TileProgramVerifier} after scheduling and activation prepacking, while \code{-{}-verify-cert} writes an auditable JSON verification record. Rather than wrapping every check in trivial SMT queries, Blaze separates genuine symbolic obligations from direct IR graph checks (Table~\ref{tab:verify_taxonomy}, Figure~\ref{fig:verify}): Z3~\cite{demoura2008z3} proves array bounds, 64-bit pointer arithmetic, and packed codec coverage (\code{z3\_smt}, caching content-hashed \code{TV-CODEC} proofs across kernels), while deterministic ring-buffer, scratch-interval, prepack, and \code{safe\_max} invariants are checked directly on the scheduled IR (\code{structural\_check}). Any failure stops compilation with a concrete counterexample.

\subsection{Stage 4: Live \code{float64} Golden Shadow}

Stages~2 and~3 check pre-emission IR and treat floating-point rounding as uninterpreted, leaving final ISA instruction emission and IEEE-754 rounding to runtime testing. Passing \code{-{}-verify-golden} compiles a second unoptimized scalar version of each function (\code{<fn>\_golden}) with \code{float64} accumulators into the same \code{.so}/\code{.dylib}. Setting \code{BLAZE\_GOLDEN=1} at runtime makes the C-ABI wrapper snapshot writable buffers, run both the target kernel and \code{<fn>\_golden} on live inputs, and check relative-$L_2$ ($\|y - y_{\text{ref}}\|_2 / \|y_{\text{ref}}\|_2 \le \tau$) and max-ULP error (logging cosine similarity for diagnostics only), with zero overhead when unset.

\section{Pre-Fusion Loop Automatic Differentiation}
\label{sec:autodiff}

Passing \code{-{}-autodiff} differentiates \code{@differentiable} functions in MLIR \emph{before} fusion planning and Lum scheduling~\cite{moses2020enzyme,paszke2021dex}. Because reverse-mode differentiation emits ordinary \code{blaze.loop\_nest} ops rather than external autograd callbacks, generated backward passes run through the exact same loop normalization, online/epilogue fusion, \code{-{}-verify} checks, and standalone C-ABI codegen across all six backends.

\subsection{How Loop-Nest Differentiation Works}

\paragraph{Certifying parallel vs.\ reduction axes.}
For each forward loop nest $Y[\beta(\mathbf{i})] \mathrel{\oplus}= f(X[\alpha(\mathbf{i})], \dots)$ and each active (non-\code{@frozen}) input $X$, the AD pass differentiates the scalar \code{RegionTerm} body and reverses how $\alpha(\mathbf{i})$ indexes $X$:
\begin{enumerate}
  \item \textbf{One-to-one reads stay parallel:} Any loop axis where distinct iterations read distinct elements of $X$ writes to disjoint locations in $\text{d}X$, and is marked parallel-safe in \code{blaze.ad\_safe\_parallel\_dims}.
  \item \textbf{Broadcast reads become explicit reductions:} Any forward parallel axis omitted from $\alpha$ (where all iterations along that axis read the same element of $X$, such as \code{weight[col]} shared across \code{row} in Listing~\ref{lst:ad}) becomes an explicit sum axis in $\text{d}X$'s backward loop nest, avoiding racy GPU atomic adds by construction.
\end{enumerate}

\begin{figure}[tbp]
\begin{lstlisting}
@differentiable
fn kernel_main(@frozen f32[] ctx, f32[] input, f32[] weight,
               f32[] row_sum_sq, f32[] output) {
  var X = view(input, [32, 128]);
  var Y = view(output, [32, 128]);
  for row in 0..32 { row_sum_sq[row] = 0.0; }
  for row in 0..32, col in 0..128 {
    row_sum_sq[row] += X[row, col] * X[row, col];
  }
  for row in 0..32, col in 0..128 {
    Y[row, col] = X[row, col]
      / sqrt(row_sum_sq[row] / 128.0 + 1e-5) * weight[col];
  }
}
\end{lstlisting}
\vspace{-4pt}
\captionof{lstlisting}{Row-wise RMSNorm marked \code{@differentiable}; \code{-{}-autodiff} emits backward loop nests with on-the-fly reduction replay and certified parallel axes.}
\label{lst:ad}
\end{figure}

\paragraph{Reduction replay, \code{@frozen} inputs, and quantized LoRA.}
Instead of saving large 2D intermediate activation tensors to DRAM, Blaze recomputes compact per-row summaries (such as the 32-float \code{row\_sum\_sq} vector in Listing~\ref{lst:ad}) on the fly during the backward pass (\emph{segment replay}) and drops identity gradient copies statically. Inputs marked \code{@frozen} skip unused forward and gradient work completely, shrinking the activation tape to \code{0\,B} when training small adapter or draft heads on top of frozen features. Because quantized weights decode through target-neutral \code{blaze\_tile.codec} ops, backward passes also propagate input gradients directly through packed \code{Q4\_K} dequantization loops for quantized LoRA without unpacking base weights to dense \code{bf16} or \code{f32} memory.

\paragraph{Two-step gradient verification.}
To separate differentiation bugs from low-precision hardware rounding (\code{TF32}, \code{BF16}, \code{FP16}), CI first checks CPU backward kernels against \code{float64} central finite differences across an 86-test suite (error rules, per-op gradients, composite layers, and fuzzed programs), then checks CUDA, Metal, and hybrid Metal+ANE backward kernels against those verified CPU gradients. Full fine-tuning, LoRA, hybrid ANE offload, and split CPU/GPU training results are listed in Table~\ref{tab:app_training} (Appendix~\ref{app:training}).

\begin{figure*}[t]
  \centering
  \includegraphics[width=\textwidth]{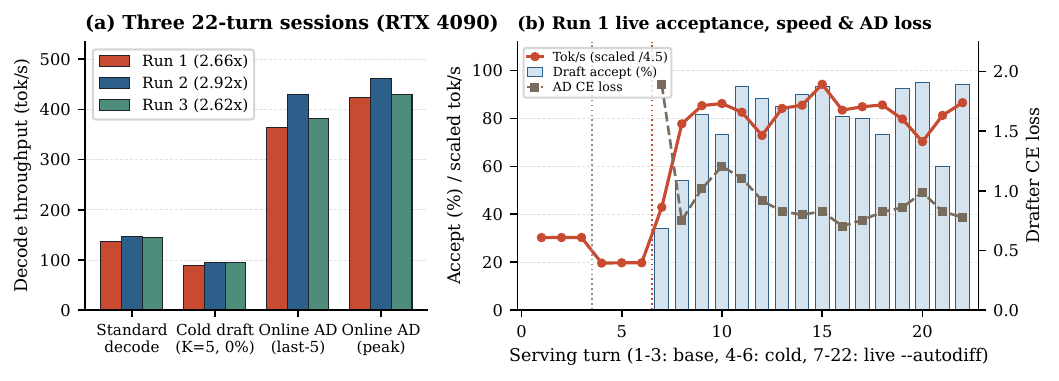}
  \caption{Live in-process speculative drafter training via \code{-{}-autodiff} during Qwen3.5-9B (\code{Q4\_K\_M}) serving on RTX~4090 (3-session table in Appendix~\ref{app:online_ad}). (a) Decode throughput across standard decoding, cold 5-token drafting ($0\%$ acceptance), and live \code{-{}-autodiff} adaptation. (b) Per-turn acceptance rate, throughput, and drafter loss.}
  \label{fig:online_ad}
\end{figure*}

\subsection{Live Speculative Draft Training in Pure C++17}
\label{sec:online_draft}

Packaging forward verification, backward gradient kernels, and fused AdamW updates inside one C-callable library lets a pure-C++17 server update model weights live in GPU memory with zero Python dependencies. In online speculative decoding~\cite{liu2024osd}, a small EAGLE-style draft head~\cite{li2025eagle3} speeds up decoding only when its proposals match the target model's output distribution on the live workload.

Linking a \code{@graph} Qwen3.5-9B (\code{Q4\_K\_M}) verifier with \code{-{}-autodiff} drafter backward kernels (\code{0\,B} activation cache via \code{@frozen} target hidden states) trains a 5-token drafter between HTTP requests using accepted target tokens. Target-model rejection sampling guarantees bit-identical greedy outputs while taking a cold untrained drafter from initial slowdown to high-acceptance speculative speedup over a 22-turn coding session (Figure~\ref{fig:online_ad}, Table~\ref{tab:app_online_ad}).

\section{Zero-Dependency Host ABI and \code{@graph} Replay}
\label{sec:abi}

Monolithic compiler runtimes hide kernel launch latency by taking control of GPU memory allocation, streams, and KV-cache layout, making them difficult to embed inside existing C++, Rust, or PyTorch servers. Blaze instead compiles each module into a standalone \code{.so} or \code{.dylib} behind a flat C ABI (\code{\_simple}) and a lightweight ${\sim}50$-line C header (\code{blaze/host.h}; Listing~\ref{lst:abi}).

\noindent\begin{minipage}{\columnwidth}
\begin{lstlisting}
blaze_gpu_set_stream(app_stream);
blaze_gpu_set_async(1);
// Call 1 checks buffer aliasing & captures graph; Call 2+ replays
qwen_decode_step_simple(&in, &weights, &kv, &logits, pos);
blaze_boundary_wait(TAG_LOGITS);
\end{lstlisting}
\vspace{-4pt}
\captionof{lstlisting}{Binding a caller stream and replaying a \code{@graph} decode step from C/C++.}
\label{lst:abi}
\vspace{4pt}
\end{minipage}

\paragraph{The \code{\_simple} C ABI and boundary events.}
For each exported function \code{foo}, Blaze generates a C symbol \code{foo\_simple} passing all array arguments ahead of scalar arguments. Every array crosses the boundary as a plain two-word struct \code{blaze\_memref \{ void *data; int64\_t size; \}} with no framework headers required. Host applications bind their own \code{cudaStream\_t} or \code{hipStream\_t} (\code{blaze\_gpu\_set\_stream}), manage paged KV caches directly~\cite{kwon2023vllm}, and wait only on specific device-to-host outputs using ring-buffered event tags (\code{blaze\_boundary\_wait}). Symbol checks (\code{nm~-u}) enforce zero external links to \code{cuBLAS}, \code{cuDNN}, \code{hipBLASLt}, \code{MPSGraph}, \code{CoreML}, \code{MKL}, or \code{ATen}.

\begin{figure}[tbp]
  \centering
  \includegraphics[width=\columnwidth]{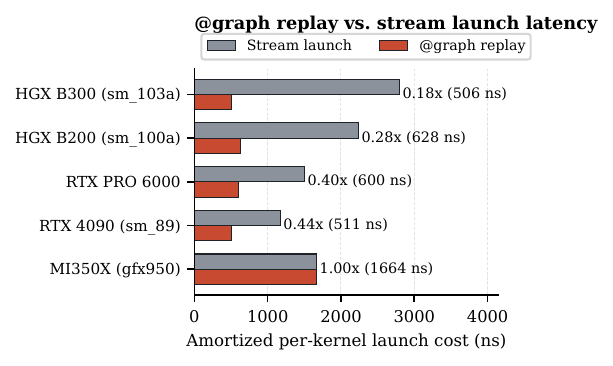}
  \caption{Amortized per-kernel launch cost under \code{@graph} replay vs.\ individual stream launches (probed values in Table~\ref{tab:app_hw}, Appendix~\ref{app:hw}).}
  \label{fig:graph_abi}
\end{figure}

\paragraph{How \code{@graph} capture and replay works.}
Marking a multi-kernel step function (such as a $100+$-launch transformer or diffusion step) with \code{@graph} wraps the compiled body in three automatic steps:
\begin{enumerate}
  \item \textbf{Static scratch packing:} Compile-time liveness analysis packs all internal \code{@scratch} arrays into one persistent device arena whose non-overlapping offsets are verified by \code{TV-SCRATCH} (Table~\ref{tab:verify_taxonomy}).
  \item \textbf{Safe first-call capture:} On Call~1, the prolog checks that writable output byte ranges $[p_i, p_i + b_i)$ do not overlap read-only inputs $[p_j, p_j + b_j)$, then captures all launches into a CUDA Graph, HIP Graph, or single Metal command buffer (\code{blaze\_gpu\_graph\_enter\_v2} / \code{exit\_v2}).
  \item \textbf{Tuple-keyed replay:} Captured graphs are keyed by the exact 64-bit tuple $\mathcal{K} = (p_1, \dots, p_m, n_1, \dots, n_m, s_1, \dots, s_k)$ of buffer pointers, lengths, and runtime scalar sizes, re-capturing or running eagerly if dynamic shapes or pointers change. Graph replay cuts per-kernel launch cost by $2.3\times$--$5.5\times$ on NVIDIA GPUs while matching stream launch latency on MI350X HIP (Figure~\ref{fig:graph_abi}, Table~\ref{tab:app_hw}), and plugs directly into \code{torch.compile(backend=\allowbreak BlazeBackend())} by compiling an unbroken PyTorch FX graph into one \code{CUDAGraph}-replayed \code{.so}.
\end{enumerate}

\section{Experimental Evaluation}
\label{sec:eval}

We evaluate Blaze across dense, MoE, and hybrid Gated-DeltaNet language models, text-to-image diffusion, vision CNNs, sparse graph and optimal-transport kernels, and on-device training across six hardware families. All measurements report warm-iteration medians on isolated machines with zero concurrent GPU workloads and zero vendor math libraries linked. Table~\ref{tab:baselines} pins the evaluated hardware stacks and peer framework versions; Table~\ref{tab:eval_summary} consolidates headline quantitative results across all evaluation dimensions, while complete per-model and per-kernel breakdowns appear in Appendices~\ref{app:e2e}--\ref{app:online_ad}.

\begin{table*}[t]
  \centering
  \caption{Pinned peer framework versions, compiler toolchains, and hardware drivers across evaluated platforms.}
  \label{tab:baselines}
  \footnotesize
  \renewcommand{\arraystretch}{1.16}
  \setlength{\tabcolsep}{4.8pt}
  \begin{tabularx}{\textwidth}{@{}l >{\raggedright\arraybackslash}p{1.80in} Y >{\raggedright\arraybackslash}p{1.52in}@{}}
    \toprule
    \textbf{Platform} & \textbf{Hardware \& System Stack} & \textbf{Evaluated Peer Baselines (Pinned Version / Commit)} & \textbf{Verification \& Timing Gate} \\
    \midrule
    Blackwell DC & HGX B200 (\code{sm\_100a}, 180\,GB) \& B300 (\code{sm\_103a}, 270\,GB); Driver \code{595.112.07}, CUDA 13.2 & \code{llama.cpp} (\code{3e23348} B200, \code{aa631e0} B300; v1.0 series), \code{vLLM 0.34.0}, \code{SGLang 0.5.23} (\code{a987a5}), \code{PyTorch 2.15.0+cu132} & Layer/first-token golden, 128K passkey ($13/13$), PSNR vs.\ BFL ref \\
    Blackwell WS & RTX PRO 6000 (\code{sm\_120}), RTX 5090 (\code{sm\_120}); CUDA 13.0 & \code{PyTorch 2.11.0+cu130}, \code{Triton 3.6.0}, NVIDIA \code{cuTile} (CUDA 13.0) & \code{float64} NumPy ref, 0\,B register spills \\
    Ada / Hopper & RTX 4090 (\code{sm\_89}, 24\,GB), H100 (\code{sm\_90a}, 80\,GB) & \code{TorchInductor} (\code{torch.compile}), \code{Triton 3.8.0}, \code{llama.cpp} (\code{USE\_GRAPHS=1}) & 31-iter interleaved \code{CUDAGraph} median \\
    AMD CDNA4 & Instinct MI350X (\code{gfx950}, 256 CUs, 288\,GB); ROCm \code{7.2.26015} & \code{PyTorch 2.11.0+rocm7.2} (\code{hipBLASLt}), \code{Triton 3.7.0+rocm7.2}, \code{Modular MAX 26.7.0}, \code{SGLang ROCm 0.5.23}, \code{llama.cpp} ROCm & \code{rocprofv3} 2-pass GPU counters, bit-exact token parity vs.\ RTX 4090 \\
    Apple Silicon & M4 Mac mini (10c \code{apple9} GPU, 512b SME, 16c ANE); LLVM 21.1.8 & \code{Mojo 1.2} (Metal), \code{Apple MLX 0.32.0} (\code{mlx-lm 0.31.3}), \code{JAX/XLA ARM 0.12}, \code{CoreML 9} (ANE dynamic) & \code{ci.sh -{}-perf metal|sme|ane|train}, \code{narrow=0}, \code{f32}/\code{f64} grad parity \\
    x86-64 CPUs & Ryzen 7 7800X3D (Zen 4), EPYC 9B45 (Zen 5), Xeon 6342 & \code{JAX/XLA CPU 0.12}, hand-intrinsics AVX-512; LLVM 21.1.7 & \code{Z3 4.15.4}, \code{Lean 4.36.0} (22 rules, \code{0 sorry}) \\
    \bottomrule
  \end{tabularx}
\end{table*}

\begin{table*}[t]
  \centering
  \caption{Consolidated cross-platform quantitative summary across end-to-end model inference, standalone kernels, \code{blaze\_torch}, FLUX.3 onboarding, and \code{-{}-autodiff} training (per-workload rows in Appendices~\ref{app:e2e}--\ref{app:online_ad}).}
  \label{tab:eval_summary}
  \footnotesize
  \renewcommand{\arraystretch}{1.15}
  \setlength{\tabcolsep}{4pt}
  \begin{tabularx}{\textwidth}{@{} >{\raggedright\arraybackslash}p{0.94in} >{\raggedright\arraybackslash}p{0.84in} >{\raggedright\arraybackslash}p{1.14in} >{\raggedright\arraybackslash}p{1.08in} Y >{\raggedright\arraybackslash}p{0.90in} @{}}
    \toprule
    \textbf{Category} & \textbf{Hardware} & \textbf{Workload Scope} & \textbf{Blaze Rate / Lat.} & \textbf{Relative to Same-Hardware Peers} & \textbf{Accuracy Gate} \\
    \midrule
    E2E LLM Decode & HGX B200/B300 & 9B--27B \code{Q4\_K\_M} (3) & $113$--$355\,\text{tok/s}$ & \textbf{1.14x--1.42x} \code{llama.cpp}; \textbf{1.20x--1.32x} \code{vLLM}/\code{SGLang} & \code{bad=0}, 128K $13/13$ \\
    E2E LLM Prefill & HGX B200/B300 & Qwen3-4B \code{BF16} & $48.1$--$49.0\text{K}\,\text{tok/s}$ & \textbf{1.18x--1.45x} pf vs.\ \code{vLLM}/\code{SGLang}; 0.97x B200 dec & Exact argmax \\
    E2E LLM Decode & AMD MI350X & BF16 (2) \& \code{Q4\_K} (3) & $105$--$932\,\text{tok/s}$ & \textbf{1.18x--1.61x} \code{llama.cpp} (0.98x Gemma); \textbf{1.02x--1.05x} MAX & 100\% == 4090 \\
    Single-Source & M4 / Zen 4 / 5090 & Unmodified \code{.blz} & $10.9$--$248.9\,\text{tok/s}$ & Identical \code{.blz} on Metal, Arm SME, AVX-512, H100, 5090 & Golden / token \\
    \midrule
    Standalone Ops & HGX B200/B300 & \code{tcgen05} BF16/FP8 & $4{,}999\,\text{GB/s}$; $2.30\,\text{PF}$ & \textbf{1.44x--2.49x} mv, \textbf{1.12x--1.18x} rect.\ GEMM, 0.85x $4096^3$ \code{cuBLASLt} & \code{f64} ref, 0\,B spill \\
    Standalone Ops & AMD MI350X & 17-op CDNA4 suite & $6{,}345\,\text{GB/s}$; $2.04\,\text{PF}$ & \textbf{1.23x} geomean vs.\ PyTorch ROCm~7.2 (11 ops) + 6 sub-byte ops & $17/17$ $rel\text{-}L_2=0$ \\
    Agentic Suites & \code{sm\_120}, MI350X, M4 & 8--13 clean-room ops & $1.6\times$--$4.9\times$ less LOC & \textbf{1.175x} Mojo~1.2 (M4 $8/8$); 0.972x cuTile; \textbf{1.58x} MI350X Iter-1 & Gate-2 \code{f64} PASS \\
    \midrule
    \code{blaze\_torch} FX & RTX 4090 & 22 HF \& Vision runs & $0.69$--$19.9\,\text{ms}$ & \textbf{1.00x--1.85x} speed \& \textbf{1.18x--3.71x} lower \code{f64} $L_2$ vs.\ \code{torch.compile} & \textbf{22/22} (TC 19/22) \\
    FLUX.3 Bring-Up & B200, MI350X, 4090 & 5.55B DiT ($1024^2$) & $0.926\,\text{s}$ B200 (16 st) & \textbf{1.63x} (B200 FP8R), \textbf{1.58x} (MI350X), \textbf{1.02x} \code{torch.compile} (4090) & $34.5$--$47.5\,\text{dB}$ \\
    \code{-{}-autodiff} \& Live & M4 / RTX 4090 & FT \& C++17 drafter & $550\,\text{ms}$; $363$--$429\,\text{tok/s}$ & \textbf{1.44x} vs.\ Apple MLX~\cite{hannun2023mlx} FT; \textbf{2.62x--2.92x} live speculative AD & Lossless tokens \\
    \bottomrule
  \end{tabularx}
\end{table*}

\begin{figure*}[t]
  \centering
  \includegraphics[width=\textwidth]{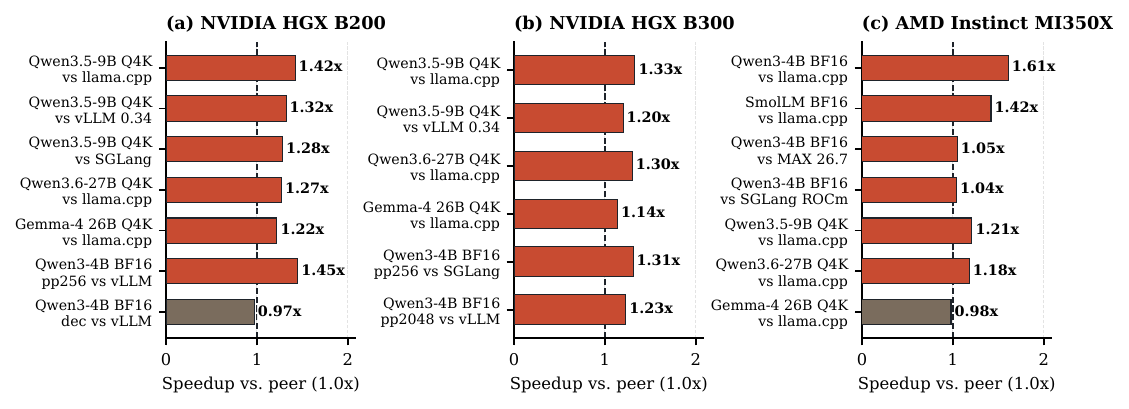}
  \caption{Datacenter GPU end-to-end inference speedup relative to same-hardware peer baselines ($1.00\times =$ dashed vertical line; Tables~\ref{tab:app_b200_b300}--\ref{tab:app_other_backends}, Appendix~\ref{app:e2e}) across (a) NVIDIA HGX B200 (\code{sm\_100a}), (b) NVIDIA HGX B300 (\code{sm\_103a}), and (c) AMD Instinct MI350X (\code{gfx950}).}
  \label{fig:dc_e2e}
\end{figure*}

\begin{figure*}[t]
  \centering
  \includegraphics[width=\textwidth]{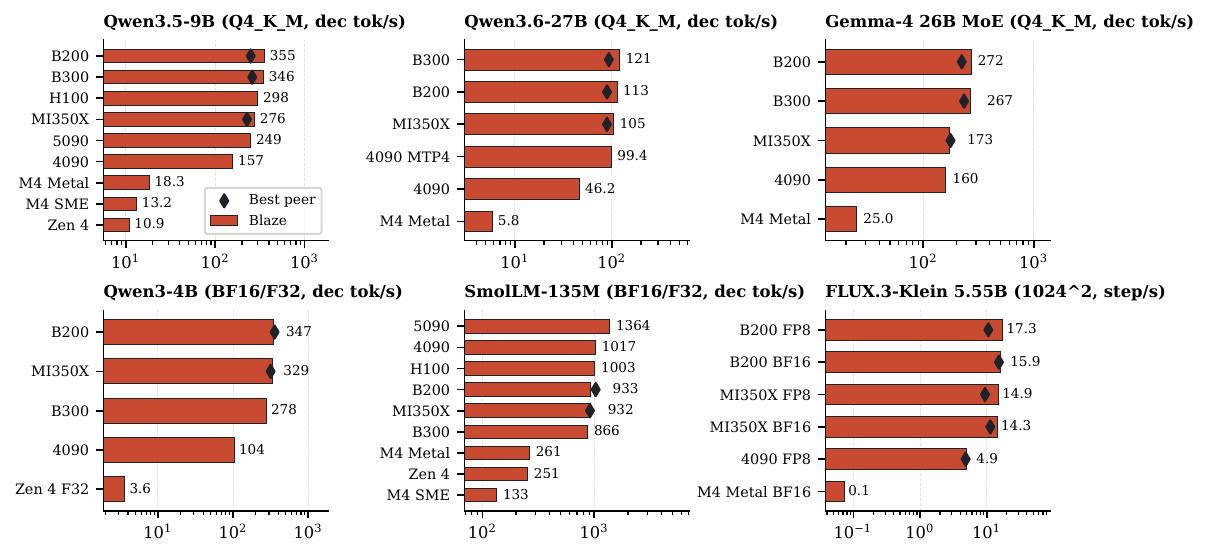}
  \caption{Single-source cross-device throughput (log scale) across six unmodified \code{.blz} model families compiled to native datacenter GPUs, workstation GPUs, Apple Metal, Arm SME, and x86 Zen~4 CPUs. Dark diamond markers indicate the best same-chip peer baseline where supported (Appendix~\ref{app:e2e}).}
  \label{fig:cross_device}
\end{figure*}

\subsection{End-to-End Model Inference}

Figures~\ref{fig:dc_e2e}--\ref{fig:cross_device} and Table~\ref{tab:eval_summary} evaluate unmodified \code{.blz} model definitions compiled across datacenter GPUs, Apple Silicon, and x86-64 CPUs (Tables~\ref{tab:app_b200_b300}--\ref{tab:app_wheel}). Three compiler mechanisms explain the observed performance profile across architectures:
\begin{enumerate}
  \item \textbf{Fused sub-byte decode without separate dequantize passes.} On Blackwell and MI350X, autoregressive \code{Q4\_K\_M} decode is memory-bandwidth bound and launch-latency sensitive. Synthesizing inline \code{blaze\_tile.codec} SWAR unpacking inside fused RMSNorm, QKV/gate-up projection, and Gated-DeltaNet recurrence stages~\cite{yang2025gateddeltanet} (replayed as one \code{@graph} step) eliminates both intermediate activation writes and per-op dispatch gaps, outperforming hand-tuned \code{llama.cpp}~\cite{gerganov2023llamacpp}, \code{vLLM}~\cite{kwon2023vllm}, and \code{SGLang}~\cite{zheng2024sglang} across 9B--27B checkpoints (while \code{SGLang}'s Triton linear-attention kernel fails at launch on \code{sm\_103a}).
  \item \textbf{Table-driven matrix-ISA retargeting on prefill.} During batched prefill, \code{blaze-tile-schedule} routes the same \code{blaze\_tile.program} to 5th-generation \code{tcgen05.mma} with Tensor Memory (TMEM) on B200/B300 and 64-lane MFMA on MI350X, outperforming \code{vLLM}, \code{SGLang}, and \code{Modular MAX}~\cite{modular2024max} without vendor BLAS calls.
  \item \textbf{Deterministic cross-vendor numerical agreement.} Because explicit \code{.blz} casts fix \code{f32} accumulation and \code{blaze-tile-schedule} parameterizes reduction trees by probed wave width (32-lane NVIDIA warps vs.\ 64-lane CDNA4 wavefronts), MI350X, B200, B300, and RTX~4090 generate bit-identical greedy token sequences and pass 32K--128K passkey retrieval gates.
\end{enumerate}

\subsection{Standalone Kernel Throughput and Envelope Boundaries}

\begin{figure}[tbp]
  \centering
  \includegraphics[width=\columnwidth]{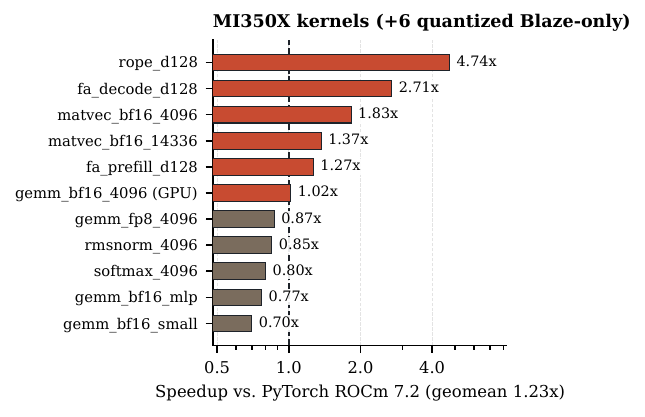}
  \caption{Schedule-free MI350X kernel speedup relative to PyTorch ROCm~7.2 across the 11 natively expressible suite ops (Tables~\ref{tab:app_mi350x_kernels}--\ref{tab:app_mi350x_counters}, Appendix~\ref{app:mi350x}). Six additional sub-byte quantized ops have no native PyTorch counterpart.}
  \label{fig:mi350x_kernels}
\end{figure}

Schedule-free standalone kernel benchmarks (Figure~\ref{fig:mi350x_kernels}, Table~\ref{tab:eval_summary}, Appendix~\ref{app:mi350x}) isolate where neutral tile synthesis matches or trails hand-written vendor assembly:
\begin{itemize}
  \item \textbf{Bandwidth- and online-reduction-bound regimes:} On tall-skinny matrix-vector products, rotary embeddings, and online FlashAttention, Blaze exceeds \code{cuBLASLt}, PyTorch ROCm~7.2, and Metal Mojo~1.2 by streaming tiles near probed HBM3e peak read bandwidth and keeping running softmax statistics in registers or TMEM with zero spills.
  \item \textbf{Compute-saturated square GEMM boundary:} While Blaze outperforms \code{cuBLASLt} on rectangular LLM projection shapes and matches \code{hipBLASLt} on-GPU duration on MI350X $4096^3$ BF16 GEMM, \code{cuBLASLt} retains a $15\%$--$18\%$ advantage on square $4096^3$ B200/B300 BF16 GEMM via persistent 2-CTA cluster multicast schedules whose sub-wave geometry is not yet exposed in \code{.lum} (Section~\ref{sec:related}).
\end{itemize}

\begin{figure*}[t]
  \centering
  \includegraphics[width=\textwidth]{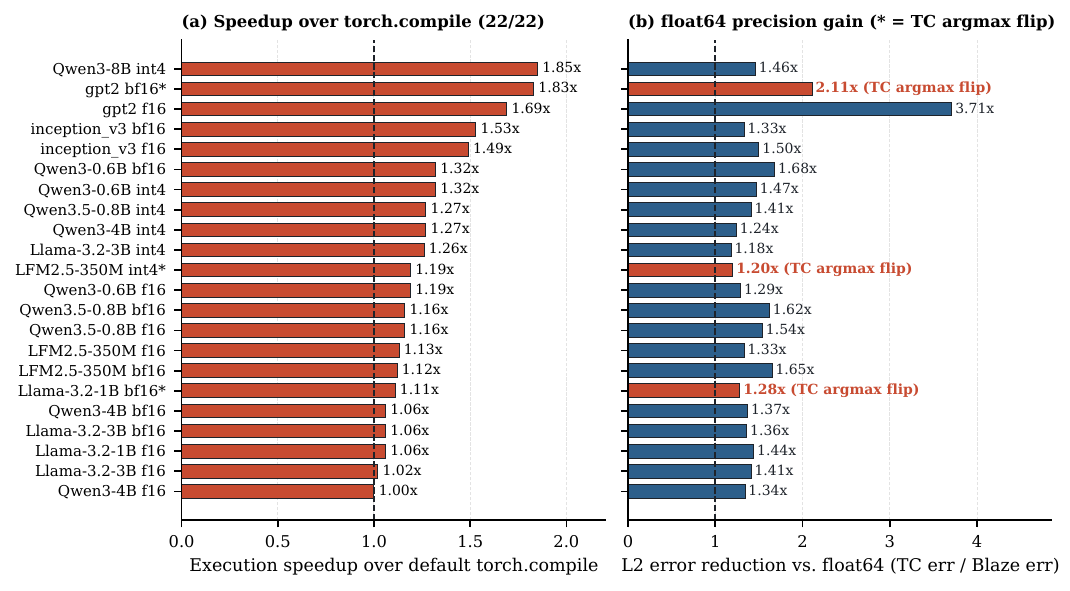}
  \caption{Evaluation of 22 unmodified HuggingFace and TorchVision configurations through \code{torch.compile(backend=BlazeBackend(), fullgraph=True)} on RTX~4090 (full table in Appendix~\ref{app:torch}). (a) Speedup over default \code{torch.compile} (TorchInductor). (b) Output $L_2$ error reduction vs.\ \code{float64} eager reference; highlighted rows mark the 3 configurations where TorchInductor flipped the \code{float64} greedy argmax while \code{blaze\_torch} matched $22/22$.}
  \label{fig:blaze_torch}
\end{figure*}

\begin{figure*}[t]
  \centering
  \includegraphics[width=\textwidth]{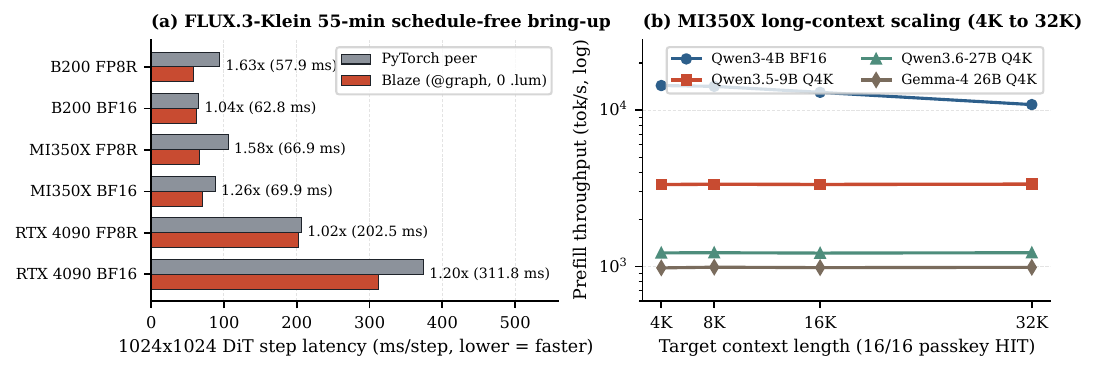}
  \caption{(a) Schedule-free 55-minute bring-up of 5.55B FLUX.3-Image-Klein ($1024 \times 1024$, 16 steps) vs.\ PyTorch across HGX B200, MI350X, and RTX~4090. (b) MI350X long-context prefill scaling from 4K to 32K tokens with $16/16$ passkey retrieval hits (Appendix~\ref{app:mi350x}).}
  \label{fig:flux3_longctx}
\end{figure*}

\subsection{Unmodified PyTorch Models via \code{torch.compile}}
\label{sec:torch}

Lowering PyTorch FX graphs directly into \code{.blz} modules via \code{BlazeBackend} captures all 22 evaluated HuggingFace and TorchVision configurations ($455$--$5{,}004$ ATen ops across dense Transformers, Gated-DeltaNet hybrids, GQA, and Inception-v3) as unbroken single-graph shared libraries with zero ATen fallbacks (Figure~\ref{fig:blaze_torch}, Table~\ref{tab:app_torch}). Beyond outperforming default TorchInductor~\cite{ansel2024pytorch2} across all 22 configurations under identical \code{CUDAGraph} replay, \code{blaze\_torch} consistently lowers output $L_2$ drift relative to \code{float64}: strict \code{f32} Tensor Core accumulation and two-phase \code{blaze\_tile.codec} INT4 dequantization avoid the reduced-precision accumulation shortcuts that cause TorchInductor to flip the greedy argmax token on three configurations.

\subsection{Zero-Schedule Model Bring-Up: FLUX.3-Image-Klein}

To test whether the shared trunk generalizes to a newly released non-LLM architecture without per-model backend engineering, we onboarded Black Forest Labs' 5.55B-parameter FLUX.3-Image-Klein flow-map diffusion transformer ($1024 \times 1024$, 16 steps in \code{BF16} and row-scaled \code{FP8}) across CUDA, ROCm, and Metal in 55 minutes from checkpoint release using one \code{.blz} source file, one C++ host runner, and zero \code{.lum} schedules (Figure~\ref{fig:flux3_longctx}a, Table~\ref{tab:eval_summary}). Initial profiling exposed one missed FP8 epilogue fusion inside \code{@graph} loops; fixing that rule once in the target-independent fusion planner simultaneously accelerated both Blackwell \code{tcgen05} and CDNA4 MFMA backends.

\section{Limitations and Related Work}
\label{sec:related}

\subsection{Limitations}

Reported measurements apply strictly to the pinned hardware and software configurations in Table~\ref{tab:baselines}. Three architectural limitations remain open:
\begin{enumerate}
  \item \textbf{Emitter-owned sub-wave geometry and irregular prefetching.} In \code{ScheduleMirror.h}, \code{.lum} controls outer macro-geometry (block and register tiles \code{tile} and \code{register\_tile}, staging depth \code{pipeline\_stages} and \code{split\_k}, wave/lane factors \code{waves\_per\_block}, \code{lane\_run}, and \code{row\_lanes}, multi-role \code{gpu\_pipeline} channels, and a closed seven-mode contraction \code{leaf} selector), whereas intra-tile kernel geometry remains fixed inside backend emitters. Specifically, MMA atom choice, sub-wave $(\text{wave}, \text{lane}, \text{reg}) \leftrightarrow (\text{row}, \text{col})$ fragment and shared-memory layouts, register traversal order, and warp-specialized irregular gather/scan prefetching cannot yet be modified through \code{.lum}. This boundary explains why Iteration-3 raw HIP and Triton agents overtake Blaze on 2D bilinear grid sampling (\code{K07}), multi-pass Mamba-2 SSD scans (\code{K10}), sparse CSR SpMM (\code{K14}), and MI350X decode layers (Appendix~\ref{app:agentic}), and why \code{cuBLASLt}'s 2-CTA cluster kernels lead on square $4096^3$ B200 GEMM.
  \item \textbf{Pre-emission formal verification TCB.} Because Lean~4 and Z3 verify algebraic/bit-vector rules and scheduled \code{blaze\_tile} IR prior to target instruction emission (Table~\ref{tab:verify_taxonomy}), final PTX/HSACO/MSL/LLVM code generation and IEEE-754 rounding behavior remain inside the trusted computing base and rely on Stage~4 \code{float64} Golden Shadow and silicon test suites.
  \item \textbf{Hybrid ANE \code{lora\_A} reduction dynamic range.} During hybrid Metal+ANE LoRA training (Table~\ref{tab:app_training}), \code{lora\_B} backward projections match \code{f32} references on the ANE, whereas \code{lora\_A} gradient reductions require \code{f32} accumulation on Metal or CPU to avoid \code{f16} underflow.
\end{enumerate}

\subsection{Related Systems}

\begin{table*}[t]
  \centering
  \caption{Architectural comparison between Blaze and representative ML compilers, kernel DSLs, and inference runtimes.}
  \label{tab:related}
  \footnotesize
  \renewcommand{\arraystretch}{1.18}
  \setlength{\tabcolsep}{4.5pt}
  \begin{tabularx}{\textwidth}{@{} >{\raggedright\arraybackslash}p{1.32in} >{\raggedright\arraybackslash}p{1.05in} >{\raggedright\arraybackslash}p{1.15in} >{\raggedright\arraybackslash}p{0.88in} >{\raggedright\arraybackslash}p{0.96in} Y @{}}
    \toprule
    \textbf{System Family} & \textbf{Math / Schedule} & \textbf{Native Targets} & \textbf{Sub-Byte Quants} & \textbf{Formal Proofs} & \textbf{Pre-Fusion AD \& Host ABI} \\
    \midrule
    Halide~\cite{ragankelley2013halide}, Exo~2~\cite{ikarashi2025exo2} & Explicit external schedule & CPU, GPU, custom ISA & Manual bit math & Coq rewrites~\cite{liu2022verified} & Halide reverse AD; C ABI \\
    Triton~\cite{tillet2019triton}, TileLang~\cite{wang2026tilelang}, TK~\cite{spector2025thunderkittens}, cuTile~\cite{nvidia2025cutile} & Coupled in kernel source & CUDA, ROCm (GPU only) & Manual shift/mask & None & Manual backward kernels \\
    TVM~\cite{chen2018tvm}, MPK~\cite{cheng2026mpk} & Schedule / megakernel & CUDA, ROCm, CPU, NPU & Fixed formats & Probabilistic eq. & Graph-level AD; runtime VM \\
    TorchInductor~\cite{ansel2024pytorch2}, XLA, IREE & Opaque compiler heuristic & CUDA, ROCm, CPU, Metal & ATen / vendor libs & None & Framework autograd coupled \\
    \code{llama.cpp}~\cite{gerganov2023llamacpp}, vLLM~\cite{kwon2023vllm}, SGLang~\cite{zheng2024sglang} & Hand-written per-ISA trees & Per-backend kernel trees & Hand-coded GGUF / INT4 & None & Inference only \\
    \midrule
    \rowcolor{absbg}\textbf{Blaze (this work)} & \textbf{\code{.blz} math + \code{.lum} schedule} & \textbf{CUDA, ROCm, Metal, SME, CPU, ANE} & \textbf{23-format registry} & \textbf{22 Lean~4 + Z3/IR} & \textbf{MLIR \code{-{}-autodiff} + zero-dep \code{@graph}} \\
    \bottomrule
  \end{tabularx}
\end{table*}

Table~\ref{tab:related} compares Blaze with five categories of prior systems:

\paragraph{Algorithm--schedule decoupling and verified rewrites.}
Halide~\cite{ragankelley2013halide} separated functional algorithm definitions from scheduling directives, later adding Coq-verified scheduling proofs~\cite{liu2022verified}, while Exo~2~\cite{ikarashi2025exo2} externalizes hardware intrinsics via extensible scheduling procedures. Blaze extends strict math--schedule separation to 23 sub-byte/block-scaled quantized formats, single-pass online reductions~\cite{dao2022flashattention,zadouri2026flashattention4}, and six heterogeneous CPU/GPU/NPU targets, combining hash-anchored Lean~4~\cite{moura2021lean4} compiler proofs with per-compile Z3~\cite{demoura2008z3} and structural IR checks inspired by translation validation~\cite{lopes2021alive2}.

\paragraph{Tile-level GPU DSLs, layout algebras, and coding agents.}
Triton~\cite{tillet2019triton}, ThunderKittens~\cite{spector2025thunderkittens}, TileLang~\cite{wang2026tilelang}, and NVIDIA \code{cuTile}~\cite{nvidia2025cutile} raise SIMT programming to tile abstractions, while CuTe~\cite{cecka2026cute} and Triton Linear Layouts~\cite{zhou2026linearlayouts} formalize hierarchical and $\mathbb{F}_2$-linear thread-value mappings inside GPU code generators. In existing tile DSLs, however, tile sizes, pointer masking, shared-memory swizzles, or pipeline stages remain interleaved in GPU-only kernel source, precluding CPU/SME/ANE retargeting, requiring separate hand-written backward kernels~\cite{zadouri2026flashattention4}, and complicating LLM kernel synthesis~\cite{ouyang2025kernelbench}. Blaze isolates loop math in \code{.blz} while keeping sub-wave layouts inside backend renderers, a boundary Section~\ref{sec:conclusion} proposes opening declaratively in \code{.lum}.

\paragraph{Whole-graph ML compilers and persistent megakernels.}
TVM~\cite{chen2018tvm}, TorchInductor~\cite{ansel2024pytorch2}, and MPK~\cite{cheng2026mpk} optimize operator graphs via learned schedule search, FX lowering, or SM-level persistent megakernels. Blaze builds on MLIR~\cite{lattner2021mlir} and probed hardware-table scheduling, bounding fusion by register pressure and compiling to zero-dependency \code{\_simple} shared libraries with tuple-validated \code{@graph} replay rather than imposing a monolithic host VM.

\paragraph{Quantized inference engines and online speculative serving.}
\code{llama.cpp}~\cite{gerganov2023llamacpp}, MARLIN~\cite{frantar2025marlin}, vLLM~\cite{kwon2023vllm}, SGLang~\cite{zheng2024sglang}, Modular MAX~\cite{modular2024max}, and Apple MLX~\cite{hannun2023mlx} rely on hand-tuned per-ISA CUDA, HIP, Metal, or SIMD kernel trees, whereas Online Speculative Decoding~\cite{liu2024osd} and EAGLE-3~\cite{li2025eagle3} depend on Python autograd frameworks to update draft weights. Blaze synthesizes multi-vendor quantized kernels from one declarative codec registry and embeds zero-tape pre-fusion \code{-{}-autodiff}~\cite{moses2020enzyme,paszke2021dex} directly inside standalone C++17 servers.

\section{Conclusion and Future Directions}
\label{sec:conclusion}

\paragraph{Conclusions on Blaze's architecture.}
Blaze shows that compiling plain scalar loops (\code{.blz}) and external schedules (\code{.lum}) through one shared, role-typed tile program (\code{blaze\_tile.program}) delivers four practical benefits across heterogeneous hardware (Table~\ref{tab:eval_summary}):
\begin{itemize}
  \item \textbf{Single-source portability without vendor math libraries.} Writing operators over typed views and one 23-format \code{blaze\_tile.codec} table lets unmodified model code target 5th-generation Blackwell Tensor Cores, 64-lane CDNA4 matrix cores, Apple Metal, Arm SME, x86 AVX-512, and the Apple ANE, turning new-model bring-up from per-ISA kernel rewrites into shared fusion rules.
  \item \textbf{Fast, layered compile-time and runtime verification.} Passing all six backends through one narrow tile IR makes verification practical on every build: \code{verify-spec} catches checkpoint mismatches before codegen, hash-anchored Lean~4 proofs keep C++ bit codecs and rewrites honest, per-compile Z3 and IR checks catch 32-bit pointer wraparound and ring-buffer bugs, and Golden Shadow checks final machine code against \code{float64} on live inputs.
  \item \textbf{Unified inference and live in-process training.} Running \code{-{}-autodiff} on loop nests \emph{before} fusion and scheduling bridges inference compilers and training frameworks, letting standalone C++ binaries fuse, verify, replay (\code{@graph}), and update weights in place without Python.
  \item \textbf{Reliable first-shot leverage for coding agents.} Keeping thread IDs, pointer strides, and barriers out of \code{.blz} gives coding agents a small, verified schedule search space (\code{-{}-emit report}, \code{-{}-emit schedule}, \code{-{}-verify}) where schedule edits cannot corrupt operator math.
\end{itemize}

\paragraph{Opening sub-wave kernel geometry in \code{.lum}.}
Our multi-round agent benchmarks also pinpoint the main limitation to lift next: while \code{.lum} controls outer tile sizes, pipeline depth, and wave counts, \emph{sub-wave kernel geometry} remains hardcoded inside C++ backend emitters behind a fixed seven-mode contraction \code{leaf} menu. Whenever squeezing out the last $15\%$--$30\%$ requires custom thread-to-element mappings, 2-CTA cluster multicast, or irregular gather/scan prefetching, agents using Blaze hit an emitter ceiling that raw HIP or Triton agents bypass by editing thread-level code directly.

Giving humans and agents that freedom does not require putting SIMT pointer math back into \code{.blz}. Because \code{blaze\_tile.program} captures hardware-independent tile math while \code{blaze\_tile.pipeline} and \code{.lum} capture hardware mapping, sub-wave geometry can move out of C++ emitters into \code{.lum} across three clean steps:
\begin{enumerate}
  \item \textbf{Table-driven hardware atoms.} Expose target MMA, async-copy, and shuffle instructions (shape, precision, alignment, and register footprint) as composable \code{.lum} primitives instead of a fixed seven-entry \code{leaf} enum~\cite{ikarashi2025exo2}.
  \item \textbf{Declarative sub-wave layout maps.} Add explicit thread-to-value and shared-memory layout descriptors in \code{.lum} and \code{blaze\_tile.pipeline} (building on CuTe~\cite{cecka2026cute} and $\mathbb{F}_2$ linear layouts~\cite{zhou2026linearlayouts}) so agents can directly reshape $(\text{wave}, \text{lane}, \text{reg}) \leftrightarrow (\text{row}, \text{col})$ assignments, register traversal orders, and irregular prefetch stages while leaving \code{.blz} and \code{-{}-autodiff} unchanged.
  \item \textbf{Z3-checked layout safety.} Verify every authored sub-wave layout and atom binding in \code{-{}-verify} via Z3 for bijectivity (no dropped or aliased elements across lanes), bank-conflict bounds, and vector alignment before thin backend renderers emit instructions, pairing low-level geometric control with compile-time safety.
\end{enumerate}

\FloatBarrier
\bibliographystyle{plainnat}
{\footnotesize\linespread{0.97}\selectfont
\bibliography{references}

@inproceedings{ragankelley2013halide,
  title     = {Halide: A Language and Compiler for Optimizing Parallelism, Locality, and Recomputation in Image Processing Pipelines},
  author    = {Ragan-Kelley, Jonathan and Barnes, Connelly and Adams, Andrew and Paris, Sylvain and Durand, Fr{\'e}do and Amarasinghe, Saman},
  booktitle = {Proceedings of the 34th ACM SIGPLAN Conference on Programming Language Design and Implementation (PLDI)},
  pages     = {519--530},
  year      = {2013}
}

@inproceedings{chen2018tvm,
  title     = {{TVM}: An Automated End-to-End Optimizing Compiler for Deep Learning},
  author    = {Chen, Tianqi and Moreau, Thierry and Jiang, Ziheng and Zheng, Lianmin and Yan, Eddie and Shen, Haichen and Cowan, Meghan and Wang, Leyuan and Hu, Yuwei and Ceze, Luis and Guestrin, Carlos and Krishnamurthy, Arvind},
  booktitle = {13th USENIX Symposium on Operating Systems Design and Implementation (OSDI)},
  pages     = {578--594},
  year      = {2018}
}

@inproceedings{lattner2021mlir,
  title     = {{MLIR}: Scaling Compiler Infrastructure for Domain Specific Computation},
  author    = {Lattner, Chris and Amini, Mehdi and Bondhugula, Uday and Cohen, Albert and Davis, Andy and Pienaar, Jacques and Riddle, River and Shpeisman, Tatiana and Vasilache, Nicolas and Zinenko, Oleksandr},
  booktitle = {IEEE/ACM International Symposium on Code Generation and Optimization (CGO)},
  pages     = {2--14},
  year      = {2021}
}

@inproceedings{ikarashi2025exo2,
  title     = {Exo 2: Growing a Scheduling Language},
  author    = {Ikarashi, Yuka and Qian, Kevin and Droubi, Samir and Reinking, Alex and Bernstein, Gilbert and Ragan-Kelley, Jonathan},
  booktitle = {Proceedings of the 30th ACM International Conference on Architectural Support for Programming Languages and Operating Systems (ASPLOS)},
  year      = {2025}
}

@article{liu2022verified,
  title   = {Verified Tensor-Program Optimization Via High-Level Scheduling Rewrites},
  author  = {Liu, Amanda and Bernstein, Gilbert Louis and Chlipala, Adam and Ragan-Kelley, Jonathan},
  journal = {Proceedings of the ACM on Programming Languages (POPL)},
  volume  = {6},
  pages   = {1--28},
  year    = {2022}
}

@inproceedings{tillet2019triton,
  title     = {Triton: An Intermediate Language and Compiler for Tiled Neural Network Computations},
  author    = {Tillet, Philippe and Kung, H. T. and Cox, David},
  booktitle = {Proceedings of the 3rd ACM SIGPLAN International Workshop on Machine Learning and Programming Languages (MAPL)},
  pages     = {10--19},
  year      = {2019}
}

@inproceedings{spector2025thunderkittens,
  title     = {{ThunderKittens}: Simple, Fast, and Adorable {AI} Kernels},
  author    = {Spector, Benjamin F. and Arora, Simran and Singhal, Aaryan and Fu, Daniel Y. and R{\'e}, Christopher},
  booktitle = {International Conference on Learning Representations (ICLR)},
  year      = {2025}
}

@inproceedings{wang2026tilelang,
  title     = {{TileLang}: Bridge Programmability and Performance in Modern Neural Kernels},
  author    = {Wang, Lei and Cheng, Yu and Shi, Yining and Mo, Zhiwen and Tang, Zhengju and Xie, Wenhao and Wu, Tong and Ma, Lingxiao and Xia, Yuqing and Xue, Jilong and Yang, Fan and Yang, Zhi},
  booktitle = {International Conference on Learning Representations (ICLR)},
  year      = {2026}
}

@misc{nvidia2025cutile,
  title        = {{CUDA Tile} Programming Guide and {Tile IR} Specification ({CUDA} 13.1)},
  author       = {{NVIDIA Corporation}},
  year         = {2025},
  howpublished = {\url{https://docs.nvidia.com/cuda/cutile-python}}
}

@article{cecka2026cute,
  title   = {{CuTe} Layout Representation and Algebra},
  author  = {Cecka, Cris},
  journal = {arXiv preprint arXiv:2603.02298},
  year    = {2026}
}

@inproceedings{zhou2026linearlayouts,
  title     = {Linear Layouts: Robust Code Generation of Efficient Tensor Computation Using {$\mathbb{F}_2$}},
  author    = {Zhou, Keren and Lezcano, Mario and Goucher, Adam and Rakhmati, Akhmed and Niu, Jeff and Lebar, Justin and Szczerbuk, Pawel and Bell, Peter and Tillet, Phil and Raoux, Thomas and Moudallal, Zahi},
  booktitle = {Proceedings of the 31st ACM International Conference on Architectural Support for Programming Languages and Operating Systems (ASPLOS)},
  year      = {2026}
}

@inproceedings{cheng2026mpk,
  title     = {{MPK}: A Compiler and Runtime for Mega-Kernelizing Tensor Programs},
  author    = {Cheng, Xinhao and Zhang, Zhihao and Zhou, Yu and Ji, Jianan and Jiang, Jinchen and Zhao, Zepeng and Xiao, Ziruo and Ye, Zihao and Huang, Yingyi and Lai, Ruihang and Jin, Hongyi and Hou, Bohan and Wu, Mengdi and Dong, Yixin and Yip, Anthony and Wang, Songting and Yang, Wenqin and Miao, Xupeng and Chen, Tianqi and Jia, Zhihao},
  booktitle = {20th USENIX Symposium on Operating Systems Design and Implementation (OSDI)},
  year      = {2026}
}

@inproceedings{ouyang2025kernelbench,
  title     = {{KernelBench}: Can {LLMs} Write Efficient {GPU} Kernels?},
  author    = {Ouyang, Anne and Guo, Simon and Arora, Simran and Zhang, Alex L. and Hu, William and R{\'e}, Christopher and Mirhoseini, Azalia},
  booktitle = {Proceedings of the 42nd International Conference on Machine Learning (ICML)},
  year      = {2025}
}

@inproceedings{ansel2024pytorch2,
  title     = {{PyTorch} 2: Faster Machine Learning Through Dynamic {Python} Bytecode Transformation and Graph Compilation},
  author    = {Ansel, Jason and Yang, Edward and He, Horace and Gimelshein, Natalia and Jain, Animesh and Voznesensky, Michael and Bao, Bin and Bell, Peter and Berard, David and Burovski, Evgeni and others},
  booktitle = {Proceedings of the 29th ACM International Conference on Architectural Support for Programming Languages and Operating Systems (ASPLOS)},
  year      = {2024}
}

@misc{hannun2023mlx,
  title        = {{MLX}: Efficient and Flexible Machine Learning on {Apple} Silicon},
  author       = {Hannun, Awni and Digani, Jagrit and Katharopoulos, Angelos and Collobert, Ronan},
  year         = {2023},
  howpublished = {\url{https://github.com/ml-explore/mlx}}
}

@misc{modular2024max,
  title        = {{MAX} and {Mojo}: Unified Heterogeneous Compute Platform},
  author       = {{Modular Inc.}},
  year         = {2024},
  howpublished = {\url{https://docs.modular.com}}
}

@misc{gerganov2023llamacpp,
  title        = {\texttt{llama.cpp}: {LLM} Inference in {C/C++}},
  author       = {Gerganov, Georgi and {contributors}},
  year         = {2023},
  howpublished = {\url{https://github.com/ggml-org/llama.cpp}}
}

@inproceedings{kwon2023vllm,
  title     = {Efficient Memory Management for Large Language Model Serving with {PagedAttention}},
  author    = {Kwon, Woosuk and Li, Zhuohan and Zhuang, Siyuan and Sheng, Ying and Zheng, Lianmin and Yu, Cody Hao and Gonzalez, Joseph and Zhang, Hao and Stoica, Ion},
  booktitle = {Proceedings of the 29th Symposium on Operating Systems Principles (SOSP)},
  pages     = {611--626},
  year      = {2023}
}

@inproceedings{zheng2024sglang,
  title     = {{SGLang}: Efficient Execution of Structured Language Model Programs},
  author    = {Zheng, Lianmin and Yin, Liangsheng and Xie, Zhiqiang and Sun, Chuyue and Huang, Jeff and Yu, Cody Hao and Cao, Shiyi and Kozyrakis, Christos and Stoica, Ion and Gonzalez, Joseph E. and Barrett, Clark and Sheng, Ying},
  booktitle = {Advances in Neural Information Processing Systems (NeurIPS)},
  volume    = {37},
  year      = {2024}
}

@inproceedings{dao2022flashattention,
  title     = {{FlashAttention}: Fast and Memory-Efficient Exact Attention with {IO}-Awareness},
  author    = {Dao, Tri and Fu, Daniel Y. and Ermon, Stefano and Rudra, Atri and R{\'e}, Christopher},
  booktitle = {Advances in Neural Information Processing Systems (NeurIPS)},
  volume    = {35},
  pages     = {16344--16359},
  year      = {2022}
}

@article{zadouri2026flashattention4,
  title   = {{FlashAttention-4}: Algorithm and Kernel Pipelining Co-Design for Asymmetric Hardware Scaling},
  author  = {Zadouri, Ted and Hoehnerbach, Markus and Shah, Jay and Liu, Timmy and Thakkar, Vijay and Dao, Tri},
  journal = {arXiv preprint arXiv:2603.05451},
  year    = {2026}
}

@inproceedings{yang2025gateddeltanet,
  title     = {Gated Delta Networks: Improving {Mamba2} with Delta Rule},
  author    = {Yang, Songlin and Kautz, Jan and Hatamizadeh, Ali},
  booktitle = {International Conference on Learning Representations (ICLR)},
  year      = {2025}
}

@inproceedings{frantar2025marlin,
  title     = {{MARLIN}: Mixed-Precision Auto-Regressive Parallel Inference on Large Language Models},
  author    = {Frantar, Elias and Castro, Roberto L. and Chen, Jiale and Hoefler, Torsten and Alistarh, Dan},
  booktitle = {Proceedings of the 30th ACM SIGPLAN Annual Symposium on Principles and Practice of Parallel Programming (PPoPP)},
  year      = {2025}
}

@inproceedings{li2025eagle3,
  title     = {{EAGLE-3}: Scaling up Inference Acceleration of Large Language Models via Training-Time Test},
  author    = {Li, Yuhui and Wei, Fangyun and Zhang, Chao and Zhang, Hongyang},
  booktitle = {Advances in Neural Information Processing Systems (NeurIPS)},
  year      = {2025}
}

@inproceedings{liu2024osd,
  title     = {Online Speculative Decoding},
  author    = {Liu, Xiaoxuan and Hu, Lanxiang and Bailis, Peter and Cheung, Alvin and Deng, Zhijie and Stoica, Ion and Zhang, Hao},
  booktitle = {Proceedings of the 41st International Conference on Machine Learning (ICML)},
  volume    = {235},
  pages     = {31131--31146},
  year      = {2024}
}

@inproceedings{demoura2008z3,
  title     = {{Z3}: An Efficient {SMT} Solver},
  author    = {De Moura, Leonardo and Bj{\o}rner, Nikolaj},
  booktitle = {International Conference on Tools and Algorithms for the Construction and Analysis of Systems (TACAS)},
  pages     = {337--340},
  year      = {2008}
}

@inproceedings{moura2021lean4,
  title     = {The {Lean 4} Theorem Prover and Programming Language},
  author    = {Moura, Leonardo de and Ullrich, Sebastian},
  booktitle = {International Conference on Automated Deduction (CADE)},
  pages     = {625--635},
  year      = {2021}
}

@inproceedings{lopes2021alive2,
  title     = {{Alive2}: Bounded Translation Validation for {LLVM}},
  author    = {Lopes, Nuno P. and Lee, Juneyoung and Hur, Chung-Kil and Liu, Zhengyang and Regehr, John},
  booktitle = {Proceedings of the 42nd ACM SIGPLAN International Conference on Programming Language Design and Implementation (PLDI)},
  pages     = {65--79},
  year      = {2021}
}

@inproceedings{moses2020enzyme,
  title     = {Instead of Rewriting Foreign Code for Machine Learning, Automatically Synthesize Fast Gradients},
  author    = {Moses, William and Churavy, Valentin},
  booktitle = {Advances in Neural Information Processing Systems (NeurIPS)},
  volume    = {33},
  pages     = {12472--12485},
  year      = {2020}
}

@article{paszke2021dex,
  title   = {Getting to the Point: Index Sets and Parallelism-Preserving Autodiff for Pointful Array Programming},
  author  = {Paszke, Adam and Johnson, Daniel D. and Duvenaud, David and Vytiniotis, Dimitrios and Radul, Alexey and Johnson, Matthew J. and Ragan-Kelley, Jonathan and Maclaurin, Dougal},
  journal = {Proceedings of the ACM on Programming Languages (ICFP)},
  volume  = {5},
  pages   = {1--29},
  year    = {2021}
}
}

\clearpage
\appendix
\onecolumn
\renewcommand{\arraystretch}{1.16}

\needspace{16\baselineskip}
\section{Multi-Backend End-to-End Model Matrix}
\label{app:e2e}

CI model suites gate throughput within $10\%$ of pinned hardware floors after discarding cold warmup iterations. Tables~\ref{tab:app_b200_b300}--\ref{tab:app_wheel} report warm medians across datacenter GPUs, workstation GPUs, Apple Silicon, and x86-64 CPUs.

\begin{table}[H]
  \centering
  \caption{End-to-end model and standalone \code{tcgen05} kernel throughput on NVIDIA HGX B200 (\code{sm\_100a}) and HGX B300 (\code{sm\_103a}).}
  \label{tab:app_b200_b300}
  \footnotesize
  \setlength{\tabcolsep}{4.5pt}
  \begin{tabularx}{\textwidth}{@{}l l l l Y l@{}}
    \toprule
    \textbf{Device} & \textbf{Workload / Model} & \textbf{Prefill / Lat.} & \textbf{Decode / Rate} & \textbf{Same-Pod Peer Baselines} & \textbf{Gate} \\
    \midrule
    HGX B200 & Qwen3.5-9B \code{Q4\_K\_M} & 3,939 tok/s & \textbf{355.1 tok/s} & llama.cpp 250.0 (\textbf{1.42x}), vLLM 269.9 (\textbf{1.32x}), SGLang 276.5 (\textbf{1.28x}) & \code{bad=0} \\
    (\code{sm\_100a}) & Qwen3.6-27B \code{Q4\_K\_M} & 1,180.7 tok/s & \textbf{113.4 tok/s} & llama.cpp 89.2 (\textbf{1.27x}; 116.3 / 1.30x eval) & \code{bad=0} \\
    & Gemma-4 26B \code{Q4\_K\_M} & 124.9 ms TTFT & \textbf{271.5 tok/s} & llama.cpp 223.2 (\textbf{1.22x}) & parity PASS \\
    & Qwen3-4B \code{BF16} & \textbf{48,140} pp2048 & 347.1 tok/s & vLLM 40,729 (\textbf{1.18x}), pp256 17,531 vs.\ 12,054 (\textbf{1.45x}), dec 356.4 (0.97x) & argmax OK \\
    & Inkling-2-Mini \code{IQ4\_XS} & 5,500 tok/s & \textbf{132.8 tok/s} & llama.cpp unsupported (schedule-free) & 16/16 exact \\
    & SmolLM-135M \code{BF16} & --- & 933.1 tok/s & llama.cpp F16 1,030.6 tok/s & tok0 == 7042 \\
    & FLUX.3-Klein ($1024^2$) & 0.926 / 1.01 s & \textbf{57.9} / \textbf{62.8 ms} & PyTorch eager 94.4 / 65.5 ms (\textbf{1.63x} / \textbf{1.04x}); TC 33.5 / 39.2 ms & 34.5 / 47.5 dB \\
    & \code{bf16\_mv} $14336\times4096$ & 23.51 $\mu$s & \textbf{4,998.9 GB/s} & cuBLASLt 3,469.9 GB/s (\textbf{1.44x}); $9728\times2560$: \textbf{3,766.7 GB/s} (\textbf{2.49x}) & 73.2\% HBM3e \\
    & \code{bf16\_gemm} $2048\times4096^2$ & 52.47 $\mu$s & \textbf{1,309.8 TF} & cuBLASLt 1,173.5 TF (\textbf{1.12x}); $4096^3$: 1,261.6 vs.\ 1,484.6 TF (0.85x) & 0 B spills \\
    & \code{fp8\_gemm} $4096^3$ \& 128K & 59.67 $\mu$s & \textbf{2,303.3 TF} & cuBLASLt 2,347.0 TF (0.98--1.04x); 128K: 27B 84.3, 9B 214.3 dec tok/s & \textbf{13/13} HIT \\
    \midrule
    HGX B300 & Qwen3.5-9B \code{Q4\_K\_M} & 4,132 tok/s & \textbf{346.0 tok/s} & llama.cpp 259.8 (\textbf{1.33x}), vLLM 288.1 (\textbf{1.20x}), SGLang fail & \code{bad=0} \\
    (\code{sm\_103a}) & Qwen3.6-27B \code{Q4\_K\_M} & 1,189.3 tok/s & \textbf{121.2 tok/s} & llama.cpp 93.1 (\textbf{1.30x}) & \code{bad=0} \\
    & Gemma-4 26B \code{Q4\_K\_M} & 98.6 ms TTFT & \textbf{266.9 tok/s} & llama.cpp 234.3 (\textbf{1.14x}) & parity PASS \\
    & Qwen3-4B \code{BF16} & \textbf{48,961} pp2048 & 277.8 tok/s & vLLM 39,926 pp2048 (\textbf{1.23x}); SGLang 13,413 vs.\ 17,580 pp256 (\textbf{1.31x}) & 17/17 exact \\
    & Inkling-2-Mini \code{IQ4\_XS} & 5,665.7 tok/s & \textbf{135.1 tok/s} & 107.4 tok/s MTP-3; llama.cpp unsupported & 74/74 exact \\
    & \code{bf16\_gemm} / \code{mv} \& 128K & 49.9 / 14.7 $\mu$s & \textbf{1,377 TF} & cuBLASLt 1,218.8 TF (\textbf{1.13x}); \code{mv} \textbf{3,403 GB/s} (\textbf{1.70x}); 128K 9B 222.1 dec & \textbf{13/13} HIT \\
    \bottomrule
  \end{tabularx}
\end{table}

\begin{table}[H]
  \centering
  \caption{End-to-end model matrix on AMD Instinct MI350X (\code{gfx950}), NVIDIA RTX~4090 (\code{sm\_89}), Apple M4 (Metal, SME, ANE), and AMD Zen~4.}
  \label{tab:app_other_backends}
  \footnotesize
  \setlength{\tabcolsep}{4.5pt}
  \begin{tabularx}{\textwidth}{@{}l l l l l Y@{}}
    \toprule
    \textbf{Backend / Device} & \textbf{Model} & \textbf{Precision} & \textbf{Prefill} & \textbf{Decode / Step} & \textbf{Peer Baseline \& Accuracy Gate} \\
    \midrule
    AMD MI350X & SmolLM-135M & \code{BF16} & 938.5 tok/s & \textbf{932.1 tok/s} & MAX 916.1, SGLang 900.2, llama.cpp 654.6; 32/32 == 4090 \\
    (\code{gfx950}) & Qwen3-4B & \code{BF16} & 14,351 tok/s & \textbf{328.6 tok/s} & SGLang 315.5, MAX 311.9, llama.cpp 203.5; 33/33 == 4090 \\
    & Qwen3.5-9B / 3.6-27B & \code{Q4\_K\_M} & 3,340 / 1,221 & \textbf{275.5} / \textbf{105.1} & llama.cpp 227.0 (\textbf{1.21x}) / 89.1 (\textbf{1.18x}); 64/64 == 4090 \\
    & Gemma-4 26B-A4B & \code{Q4\_K\_M} & 978 tok/s & 173.3 tok/s & llama.cpp 176.5 (0.98x); 33/33 == 4090, 4/4 passkey HIT \\
    & FLUX.3-Klein ($1024^2$) & \code{FP8R}/\code{BF16} & 1.07 / 1.12 s & \textbf{66.9} / \textbf{69.9 ms} & PyTorch ROCm 105.9 / 88.2 ms (\textbf{1.58x} / \textbf{1.26x}); PSNR 40.2/45.7 \\
    \midrule
    NVIDIA RTX 4090 & Qwen3.5-9B / 3.6-27B & \code{Q4\_K\_M} & 8,026 / 2,312 & 157.3 / 46.2 & golden PASS, \code{bad=0}; 27B MTP-4: \textbf{99.4 tok/s} (64/64 exact) \\
    (\code{sm\_89}) & Qwen3-4B / Gemma-4 26B & \code{BF16}/\code{Q4\_K} & 16,338 / 251 ms & 104.2 / 160.5 & 64/64 exact, 3/3 HF argmax; Gemma layer $\cos \ge 0.999$ \\
    & Inkling-2 / SmolLM-135M & \code{IQ4\_XS}/\code{BF16} & 4,562 / --- & 113.8 / 921.0 & 16-tok prefix MATCH (\code{narrow=0}); argmax == 7042 \\
    & FLUX.3-Klein ($1024^2$) & \code{FP8R}/\code{BF16} & --- & 202.5 / 311.8 ms & PSNR 40.75 / 40.58 dB; \textbf{1.02x} \code{torch.compile} (FP8R) \\
    \midrule
    Metal (\code{apple9}) & Gemma-4 26B / Qwen3.5-9B & \code{Q4\_K\_M} & 267.0 / 186.4 & 25.04 / 18.3 & coherent, +113.7\% / +9.7\% pf vs.\ floor, \code{narrow=0} \\
    M4 Mac mini & Qwen3.6-27B / Inkling-2 & \code{Q4\_K}/\code{IQ4\_XS} & 35.5 / 196.8 & 5.8 / 15.54 & coherent / 16-tok golden MATCH, \code{narrow=0} \\
    & SmolLM / FLUX.3 ($1024^2$) & \code{BF16} & 232.5 / --- & 261.0 / 13.7 s & argmax == 7042; FLUX.3 $\cos = 1.0000$ vs.\ RTX 4090 \\
    \midrule
    Arm SME (M4) & Qwen3.5-9B / SmolLM & \code{Q4\_K}/\code{BF16} & 41.1 / 100.2 & 13.2 / 133.8 & \code{leaves=0}, OMP 1T==8T exact; argmax == 7042 \\
    Zen 4 AVX-512 & Qwen3.5-9B / SmolLM & \code{Q4\_K}/\code{F32} & 99.0 / 263.2 & 10.9 / 251.0 & Stories110M 138.8 tok/s; deterministic warm == run hash \\
    Apple ANE (M4) & K01 BF16 GEMM / LoRA & \code{F16} HWX & --- & 2,582.5 $\mu$s & \textbf{1.42x} CoreML 9 (3,659 $\mu$s), 448 LoRA disp./step, 133/133 PASS \\
    \bottomrule
  \end{tabularx}
\end{table}

\begin{table}[H]
  \centering
  \caption{Prebuilt \code{v0.4.0-alpha} wheel multi-architecture verification across 8 cloud/server targets (zero \code{hipcc} or host SDK build).}
  \label{tab:app_wheel}
  \footnotesize
  \setlength{\tabcolsep}{4.5pt}
  \begin{tabularx}{\textwidth}{@{}l l Y l l@{}}
    \toprule
    \textbf{Device} & \textbf{Target} & \textbf{Kernel Throughput (Default $\to$ Tuned)} & \textbf{Models (Prefill / Decode)} & \textbf{Gate} \\
    \midrule
    NVIDIA H100 80GB & \code{sm\_90a} & \code{vec\_add} 1,945 GB/s; BF16 $4096^3$ 311.3 $\to$ \textbf{499.5 TF} & Qwen3.5-9B \textbf{4,841 / 298.2} & $rel\text{-}L_2 = 4.45\times 10^{-6}$ \\
    NVIDIA A100 80GB & \code{sm\_80} & \code{vec\_add} 1,313 GB/s; BF16 $4096^3$ 161.6 $\to$ \textbf{227.4 TF} & Qwen3.5-9B \textbf{2,400 / 168.1} & PyTorch \code{cu132} $rel\text{-}L_2=0$ \\
    NVIDIA RTX 5090 & \code{sm\_120} & \code{vec\_add} 1,560 GB/s; BF16 $4096^3$ 148.3 $\to$ \textbf{166.7 TF} & Qwen3.5-9B \textbf{7,068 / 248.9} & 79.6\% FP32-accum peak \\
    NVIDIA A40 & \code{sm\_80/86} & \code{vec\_add} 526 GB/s; BF16 $4096^3$ \textbf{94.0 TF} & SmolLM 556 / 682 tok/s & 63\% peak, ref PASS \\
    AMD EPYC 9B45 (Zen 5) & \code{cpu} & \code{vec\_add} 130.4 GB/s; F32 $1024^3$ \textbf{603.5 GF} & Qwen3.5-9B \textbf{82.3 / 16.1} & \code{tok0=248046}, AD PASS \\
    Intel Xeon Gold 6342 & \code{avx512} & F32 $1024^3$ \textbf{465.4 GF}; Q4\_K 38.1, Q8\_0 82.5 GB/s & SmolLM \textbf{217.4 / 197.0} & 91--96\% VNNI, 0 \code{SIGILL} \\
    Xeon Broadwell (AVX2) & \code{cpu} & \code{vec\_add} 21.9 GB/s; F32 $1024^3$ 47.0 GF; Q4\_K 3.22 GB/s & SmolLM 13.1 / 15.4 tok/s & 0 \code{\%zmm}, 0 \code{SIGILL} \\
    Linux ARM64 (\code{aarch64}) & \code{neon}/cross & NEON \code{matmul\_128} $2.02\times10^{-7}$; offline \code{gfx950}/\code{sm\_90a} & 28/28 unit \& 6/6 sec PASS & max \code{GLIBC\_2.34} \\
    \bottomrule
  \end{tabularx}
\end{table}

\needspace{18\baselineskip}
\section{AMD Instinct MI350X Kernels, \code{rocprofv3} Counters, and Long Context}
\label{app:mi350x}

Tables~\ref{tab:app_mi350x_kernels} and~\ref{tab:app_mi350x_counters} report the 17-kernel MI350X suite ($rel\text{-}L_2 = 0.00$) against PyTorch ROCm~7.2 and two-pass \code{rocprofv3} hardware counters; long-context 4K--32K passkey scaling ($16/16$ HIT across four models) is plotted in Figure~\ref{fig:flux3_longctx}b.

\begin{table}[H]
  \centering
  \caption{MI350X (\code{gfx950}, 256 CUs, 6,468 GB/s probed read BW) 17-kernel suite vs.\ PyTorch ROCm~7.2 (\code{N/E} = not natively expressible in PyTorch). GPU durations in parentheses come from two-pass \code{rocprofv3} counters.}
  \label{tab:app_mi350x_kernels}
  \footnotesize
  \setlength{\tabcolsep}{5.2pt}
  \begin{tabular}{@{}l r r r r l@{}}
    \toprule
    \textbf{Kernel} & \textbf{Blaze ($\mu$s)} & \textbf{Blaze Rate} & \textbf{PyTorch ROCm 7.2 ($\mu$s)} & \textbf{PyTorch Rate} & \textbf{Speedup vs.\ PyTorch} \\
    \midrule
    \code{gemm\_fp8\_4096} & 67.4 (65.0 GPU) & 2,037.9 TF & 58.5 & 2,348.8 TF & 0.87x \\
    \code{gemm\_mxfp4\_4096} & 103.8 (98.1 GPU) & 1,324.1 TF & N/E & N/E & Blaze only \\
    \code{gemm\_bf16\_4096} & 155.6 (117.5 GPU) & 883.1 TF (1,170 GPU) & 119.8 & 1,147.5 TF & 0.77x (\textbf{1.02x GPU}) \\
    \code{gemm\_bf16\_mlp} & 87.5 (80.7 GPU) & 527.8 TF & 67.6 & 682.5 TF & 0.77x \\
    \code{gemm\_bf16\_small} & 20.5 & 265.4 TF & 14.3 & 380.4 TF & 0.70x \\
    \code{matvec\_bf16\_4096x14336} & 18.5 & \textbf{6,344.5 GB/s} & 25.3 & 4,649.8 GB/s & \textbf{1.37x} (98\% HBM BW) \\
    \code{matvec\_bf16\_4096} & 7.0 & 4,769.7 GB/s & 12.8 & 2,617.5 GB/s & \textbf{1.83x} \\
    \code{matvec\_q4k\_4096x14336} & 14.8 & 2,231.0 GB/s & N/E & N/E & Blaze only \\
    \code{matvec\_q8\_0\_4096} & 12.5 & 1,431.3 GB/s & N/E & N/E & Blaze only \\
    \code{matvec\_q6k\_4096} & 12.2 & 1,127.4 GB/s & N/E & N/E & Blaze only \\
    \code{matvec\_mxfp4\_4096} & 9.3 & 964.4 GB/s & N/E & N/E & Blaze only \\
    \code{matvec\_q4k\_4096} & 10.0 & 943.6 GB/s & N/E & N/E & Blaze only \\
    \code{fa\_prefill\_d128} & 28.8 & 74.7 TF & 36.6 & 58.7 TF & \textbf{1.27x} \\
    \code{fa\_decode\_d128} & 13.8 & 1.21 TF & 37.5 & 0.45 TF & \textbf{2.71x} \\
    \code{rope\_d128} & 7.6 & 2,219.2 GB/s & 36.0 & 465.5 GB/s & \textbf{4.74x} \\
    \code{rmsnorm\_4096} & 6.8 & 1,227.6 GB/s & 5.8 & 1,453.5 GB/s & 0.85x \\
    \code{softmax\_4096} & 7.2 & 2,317.3 GB/s & 5.8 & 2,902.9 GB/s & 0.80x \\
    \midrule
    \textbf{11-Kernel Geometric Mean} & --- & --- & --- & --- & \textbf{1.23x} (17/17 $rel\text{-}L_2 = 0$) \\
    \bottomrule
  \end{tabular}
\end{table}

\begin{table}[H]
  \centering
  \caption{Two-pass \code{rocprofv3} hardware counters for matrix-core GEMM kernels on AMD Instinct MI350X.}
  \label{tab:app_mi350x_counters}
  \footnotesize
  \setlength{\tabcolsep}{4.8pt}
  \begin{tabular}{@{}l l r r r r r r r r r@{}}
    \toprule
    \textbf{Suite Kernel} & \textbf{Dispatched Symbol} & \textbf{WG} & \textbf{LDS (B)} & \textbf{VGPR} & \textbf{Dur ($\mu$s)} & \textbf{MFMA} & \textbf{LDS} & \textbf{Conf.} & \textbf{WAIT} & \textbf{R/W (MB)} \\
    \midrule
    \code{gemm\_bf16\_4096} & \code{dense\_0\_256x256x64} & 512 & 131,072 & 104 & 117.5 & 4.19M & 4.33M & 0.12 & 4.35M & 96.1 / 64.2 \\
    \code{gemm\_bf16\_mlp} & \code{dense\_0\_64x128x128} & 512 & 98,304 & 88 & 80.7 & 1.41M & 4.24M & 0.02 & 0.58M & 86.0 / 8.0 \\
    \code{gemm\_fp8\_4096} & \code{dense\_2\_256x256x128} & 512 & 131,072 & 104 & 65.0 & 1.05M & 1.70M & 0.31 & 1.90M & 48.0 / 64.2 \\
    \code{gemm\_mxfp4\_4096} & \code{bs\_mxfp4\_256x256x128} & 512 & 102,400 & 112 & 83.2 & 1.05M & 1.75M & 0.30 & 2.76M & 33.6 / 64.3 \\
    \bottomrule
  \end{tabular}
\end{table}

\needspace{18\baselineskip}
\section{Clean-Room Coding-Agent Evaluation Across Six Backends}
\label{app:agentic}

Tables~\ref{tab:app_agent_sm120}--\ref{tab:app_agent_cpu_npu} report the clean-room coding-agent evaluations across NVIDIA Blackwell (\code{sm\_120}, B200, B300), AMD MI350X (\code{gfx950}), Apple M4 (Metal, Arm SME, ANE), and AMD Zen~4 x86-64 CPUs.

\begin{table}[H]
  \centering
  \caption{Clean-room coding-agent results on NVIDIA Blackwell \code{sm\_120} (RTX PRO 6000 Server Edition, CUDA 13.0, 0\,B spills across all 10 kernels; \code{L} = non-comment lines of code).}
  \label{tab:app_agent_sm120}
  \footnotesize
  \setlength{\tabcolsep}{3.4pt}
  \begin{tabular}{@{}l l r r r r r r r r@{}}
    \toprule
    \textbf{ID} & \textbf{Workload} & \textbf{Blaze ($\mu$s/L)} & \textbf{$rel\text{-}L_2$} & \textbf{Regs} & \textbf{cuTile ($\mu$s/L)} & \textbf{Triton ($\mu$s/L)} & \textbf{CUDA ($\mu$s/L)} & \textbf{vs.\ cuTile} & \textbf{vs.\ Tr.} \\
    \midrule
    K01 & BF16 GEMM+Bias & 36.97 / 28 & $2.05\text{e-}6$ & 128 & 36.91 / 72 & 39.00 / 74 & 40.99 / 204 & 1.00x & \textbf{1.06x} \\
    K02 & GroupNorm+SiLU & 37.12 / 52 & $8.61\text{e-}8$ & 36 & 32.17 / 77 & 24.35 / 109 & 23.20 / 157 & 0.87x & 0.66x \\
    K05 & AdaLN-Zero & 11.44 / 22 & $2.28\text{e-}8$ & 40 & 16.49 / 78 & 13.97 / 55 & 12.34 / 93 & \textbf{1.44x} & \textbf{1.22x} \\
    K07 & Bilinear GridSample & 37.78 / 34 & $4.61\text{e-}6$ & 38 & 12.35 / 81 & 11.71 / 85 & 12.33 / 85 & 0.33x & 0.31x \\
    K08 & Q4\_K MM+Res+RMS & 15.90 / 26 & $6.84\text{e-}3$ & 79 & 22.59 / 110 & 20.53 / 126 & 20.51 / 251 & \textbf{1.42x} & \textbf{1.29x} \\
    K10 & Mamba-2 SSD scan & 23.40 / 90 & $1.99\text{e-}7$ & 128 & 18.41 / 146 & 16.98 / 120 & 18.48 / 207 & 0.79x & 0.73x \\
    K12 & Softcap CE+dLogits & 252.17 / 50 & $5.97\text{e-}8$ & 40 & 183.05 / 88 & 182.96 / 74 & 182.14 / 138 & 0.73x & 0.73x \\
    K14 & CSR Graph Attention & 12.13 / 24 & $1.03\text{e-}7$ & 32 & 28.73 / 75 & 14.41 / 73 & 14.37 / 131 & \textbf{2.37x} & \textbf{1.19x} \\
    K15 & Log Sinkhorn OT & 100.11 / 51 & $2.05\text{e-}7$ & 48 & 131.25 / 127 & 53.03 / 94 & 40.98 / 149 & \textbf{1.31x} & 0.53x \\
    K18 & Blockwise FP8 GEMM & 58.98 / 56 & $3.84\text{e-}5$ & 208 & 43.01 / 124 & 37.24 / 132 & 34.86 / 269 & 0.73x & 0.63x \\
    \midrule
    \textbf{All} & \textbf{10/10 Gate-2 PASS} & \textbf{433 L} & --- & \textbf{0 B spill} & 978 L (2.26x) & 942 L (2.18x) & 1,684 L (3.89x) & \textbf{0.972x} & 0.767x \\
    \bottomrule
  \end{tabular}
\end{table}

\begin{table}[H]
  \centering
  \caption{Clean-room coding-agent results on AMD Instinct MI350X \code{gfx950} (10 standalone kernels + 3 full 27B/MoE decode layers, converged iteration 3; \code{L} = non-comment lines of code).}
  \label{tab:app_agent_mi350x}
  \footnotesize
  \setlength{\tabcolsep}{4.5pt}
  \begin{tabular}{@{}l l r r r r r@{}}
    \toprule
    \textbf{ID} & \textbf{Workload} & \textbf{Blaze ($\mu$s/L)} & \textbf{ROCm Triton ($\mu$s/L)} & \textbf{Raw HIP ($\mu$s/L)} & \textbf{vs.\ Triton} & \textbf{vs.\ Raw HIP} \\
    \midrule
    K01 & BF16 GEMM & 22.20 / 9 & 19.89 / 112 & 49.60 / 132 & 0.90x & \textbf{2.23x} \\
    K02 & GroupNorm+SiLU & 48.40 / 35 & 30.30 / 157 & 19.36 / 158 & 0.63x & 0.40x \\
    K05 & AdaLN-Zero & 13.51 / 23 & 19.24 / 88 & 14.21 / 90 & \textbf{1.42x} & \textbf{1.05x} \\
    K07 & Bilinear GridSample & 18.56 / 28 & 15.39 / 93 & 11.89 / 97 & 0.83x & 0.64x \\
    K08 & Q4\_K+Res+RMSNorm & 19.46 / 12 & 33.50 / 153 & 26.40 / 215 & \textbf{1.72x} & \textbf{1.36x} \\
    K10 & Mamba-2 SSD scan & 126.30 / 76 & 47.10 / 160 & 40.80 / 188 & 0.37x & 0.32x \\
    K12 & Softcap CE+dLogits & 117.10 / 33 & 82.70 / 87 & 64.10 / 131 & 0.71x & 0.55x \\
    K14 & CSR Graph SpMM & 93.00 / 35 & 19.34 / 72 & 21.70 / 99 & 0.21x & 0.23x \\
    K15 & Sinkhorn OT & 173.50 / 46 & 350.20 / 84 & 95.20 / 152 & \textbf{2.02x} & 0.55x \\
    K18 & Blockwise FP8 GEMM & 47.90 / 30 & 45.60 / 171 & 29.30 / 236 & 0.95x & 0.61x \\
    M1 & Qwen3.6-27B DeltaNet layer & 179.70 / 106 & 162.10 / 360 & 139.30 / 410 & 0.90x & 0.78x \\
    M2 & Qwen3.6-27B GQA layer & 231.10 / 134 & 180.40 / 432 & 145.30 / 468 & 0.78x & 0.63x \\
    M3 & Inkling-2 MoE layer & 167.70 / 188 & 182.00 / 577 & 137.00 / 644 & \textbf{1.09x} & 0.82x \\
    \midrule
    \textbf{Median} & \textbf{13/13 Accepted} & \textbf{35 L (1.0x)} & 153 L (4.37x) & 158 L (4.51x) & \textbf{1.58x} at Iter 1 & --- \\
    \bottomrule
  \end{tabular}
\end{table}

\begin{table}[H]
  \centering
  \caption{Schedule-free Blaze Metal vs.\ Mojo~1.2 (M4 Mac mini, 8/8 faster) and Blackwell B200/B300 3-step clean-room hill climbs.}
  \label{tab:app_agent_apple_dc}
  \footnotesize
  \setlength{\tabcolsep}{4.2pt}
  \begin{tabular}{@{}l r r r r @{\hspace{12pt}} l l r r r@{}}
    \toprule
    \multicolumn{5}{c}{\textbf{Metal M4 Mac mini (Schedule-Free vs.\ Mojo~1.2)}} & \multicolumn{5}{c}{\textbf{Blackwell B200 / B300 3-Step Hill Climb}} \\
    \cmidrule(r){1-5} \cmidrule(l){6-10}
    \textbf{Kernel} & \textbf{Blaze $\mu$s/L} & \textbf{Mojo $\mu$s/L} & \textbf{Spd.} & \textbf{LOC} & \textbf{GPU} & \textbf{Kernel} & \textbf{Blaze $0\!\to\!$Best} & \textbf{Triton $\mu$s/L} & \textbf{vs.\ Tr.} \\
    \midrule
    K01 BF16 GEMM & 2,597 / 19 & 2,680 / 228 & \textbf{1.03x} & 12.0x & B200 & K01 BF16 $4096^3$ & 109.3$\to$\textbf{107.8}/14 & 112.9 / 30 & \textbf{1.05x} \\
    K02 GroupNorm & 1,045 / 45 & 1,090 / 199 & \textbf{1.04x} & 4.4x & B200 & K02 BF16 mv & 30.0$\to$\textbf{29.1}/11 & 29.8 / 18 & \textbf{1.02x} \\
    K03 DW+PW Conv & 355 / 40 & 387 / 251 & \textbf{1.09x} & 6.3x & B200 & K03 Q4\_K mv & 13.1$\to$\textbf{12.7}/12 & N/E (2.23 TB/s) & PASS \\
    K05 AdaLN-Zero & 785 / 24 & 845 / 170 & \textbf{1.08x} & 7.1x & B300 & K01 BF16 $4096^3$ & 106.4$\to$\textbf{103.8}/14 & 114.1 / 30 & \textbf{1.10x} \\
    K07 GridSample & 467 / 58 & 468 / 156 & \textbf{1.00x} & 2.7x & B300 & K02 BF16 mv & 29.7$\to$\textbf{28.9}/11 & 30.4 / 18 & \textbf{1.05x} \\
    K08 Q4\_K+RMS & 563 / 29 & 664 / 277 & \textbf{1.18x} & 9.6x & B300 & K03 Q4\_K mv & 12.5$\to$\textbf{12.1}/12 & N/E (2.35 TB/s) & PASS \\
    K11 DeformAttn & 118 / 82 & 215 / 160 & \textbf{1.83x} & 2.0x & & & & & \\
    K15 Sinkhorn & 148 / 41 & 197 / 202 & \textbf{1.33x} & 4.9x & & & & & \\
    \textbf{All (8/8 faster)} & \textbf{338 L} & 1,643 L & \textbf{1.18x} & \textbf{4.9x} & & & & & \\
    \bottomrule
  \end{tabular}
\end{table}

\begin{table}[H]
  \centering
  \caption{Clean-room coding-agent kernel results on AMD Zen~4 AVX-512 CPU (vs.\ JAX/XLA CPU~0.12) and Apple M4 Arm SME / ANE (vs.\ JAX/XLA ARM~0.12 and CoreML~9; $7/8$ kernels faster on M4).}
  \label{tab:app_agent_cpu_npu}
  \footnotesize
  \setlength{\tabcolsep}{5pt}
  \begin{tabularx}{\textwidth}{@{}l l l l Y@{}}
    \toprule
    \textbf{Platform} & \textbf{Peer Baseline} & \textbf{Workload ID \& Operation} & \textbf{Speedup vs.\ Peer} & \textbf{Code Volume / Lowering Note} \\
    \midrule
    AMD Zen 4 CPU & JAX/XLA CPU 0.12 & \code{K02} GroupNorm+SiLU / \code{K05} AdaLN-Zero & \textbf{1.28x} / \textbf{1.39x} & Single fused AVX-512 loop nest \\
    AMD Zen 4 CPU & JAX/XLA CPU 0.12 & \code{K04} Fused AdamW / \code{K14} CSR Attention & \textbf{1.03x} / \textbf{2.22x} & $3.0\times$ fewer LOC on \code{K04}; zero vendor MKL \\
    Apple M4 ANE & CoreML 9 (\code{f16}) & \code{K01} BF16/F16 Matrix Multiplication & \textbf{1.42x} & Direct HWX program ($2{,}582.5$ vs.\ $3{,}659\,\mu\text{s}$) \\
    Apple M4 SME & JAX/XLA ARM 0.12 & \code{K08} Q4\_K+RMSNorm / \code{K04} AdamW / \code{K12} Softcap CE & \textbf{1.76x} / \textbf{1.61x} / \textbf{1.51x} & Native 512-bit outer-product SME \& NEON ($7/8$ wins) \\
    \bottomrule
  \end{tabularx}
\end{table}

\needspace{16\baselineskip}
\section{Compile-Time Autodiff (\code{-{}-autodiff}) and On-Device Training}
\label{app:training}

Table~\ref{tab:app_training} summarizes end-to-end training and gradient verification across Metal, ANE, CUDA, and Zen~4 CPU ($86/86$ AD bench tests passing across tiers T0--T3).

\begin{table}[H]
  \centering
  \caption{Compile-time \code{-{}-autodiff} training and gradient verification summary across backends.}
  \label{tab:app_training}
  \footnotesize
  \setlength{\tabcolsep}{5pt}
  \begin{tabularx}{\textwidth}{@{}l l l Y@{}}
    \toprule
    \textbf{Training Regime} & \textbf{Device} & \textbf{Measured Result} & \textbf{Verification Gate / Breakdown} \\
    \midrule
    \code{f32} full-param FT vs.\ Apple MLX & M4 Mac mini (Metal) & \textbf{550.0 ms} vs.\ 791.3 ms (\textbf{1.44x}) & MLX: 145.8 ms fwd+bwd + 645.5 ms unfused Adam; Blaze: fused \code{adam\_step.blz} \\
    Qwen3-0.6B rank-16 LoRA (500 steps) & M4 Mac mini (Metal) & \textbf{602.4 tok/s}, 0.426 s/step & Eval loss within $6\times10^{-4}$, train loss within $3\times10^{-3}$ of PyTorch \code{f32} \\
    Hybrid Metal fwd + ANE bwd LoRA & M4 Metal + 16c ANE & 269.1 tok/s, 0.981 s/step & 448 ANE dispatches/step; \code{lora\_B} parity vs.\ \code{f32} at $T \in \{64,128,256\}$ \\
    Qwen3-0.6B 28-layer full FT ($T=64$) & RTX 4090 (\code{sm\_89}) & $5.1\text{ s} \to 1.09\text{ s} \to \textbf{0.24 s/step}$ & 44/44 buffers vs.\ CPU oracle, $\cos = 1.000000$, $rel\text{-}L_2 \le 2.2\times10^{-3}$ \\
    Split x86 CPU fwd + CUDA GPU bwd & Zen 4 + RTX 4090 & Loss $4.70 \to 3.0\times10^{-5}$ (25 st) & Seamless cross-device pairing over identical \code{\_simple} C ABI \\
    Quantized \code{Q4\_K} LoRA (\code{q4k\_lora}) & CPU, CUDA, Metal & CPU loss $5.35 \to 0.069$ & CUDA eval CE $5.05 \to 4.74$; AD directly through packed \code{Q4\_K} dequant loops \\
    \bottomrule
  \end{tabularx}
\end{table}

\needspace{20\baselineskip}
\section{The 22-Configuration \code{blaze\_torch} (\code{torch.compile}) Benchmark}
\label{app:torch}

Table~\ref{tab:app_torch} reports all 22 \code{blaze\_torch} configurations on RTX~4090 (batch~1, sequence~16 for LMs, $1\times3\times299\times299$ for \code{inception\_v3}, 31 interleaved \code{CUDAGraph} iterations, zero ATen fallbacks, audited via \code{nm -u}).

\begin{table}[H]
  \centering
  \caption{Complete 22-configuration \code{blaze\_torch} vs.\ default \code{torch.compile} (TorchInductor) benchmark on RTX~4090 ($0$ ATen fallbacks across all 22 runs).}
  \label{tab:app_torch}
  \footnotesize
  \setlength{\tabcolsep}{4.5pt}
  \begin{tabular}{@{}l l r r r r r c@{}}
    \toprule
    \textbf{Model} & \textbf{Dtype} & \textbf{Eager (ms)} & \textbf{Inductor (ms)} & \textbf{\code{blaze\_torch} (ms)} & \textbf{Speedup} & \textbf{\code{f64} $L_2$ Gain} & \textbf{Argmax (Blaze/TC)} \\
    \midrule
    \code{LiquidAI/LFM2.5-350M} & \code{bfloat16} & 6.55 & 1.65 & \textbf{1.47} & \textbf{1.12x} & 1.65x & Pass / Pass \\
    \code{LiquidAI/LFM2.5-350M} & \code{float16} & 6.64 & 1.70 & \textbf{1.50} & \textbf{1.13x} & 1.33x & Pass / Pass \\
    \code{LiquidAI/LFM2.5-350M} & \code{int4} & 17.79 & 2.33 & \textbf{1.96} & \textbf{1.19x} & 1.20x & \textbf{Pass / Fail} \\
    \code{Qwen/Qwen3-0.6B} & \code{bfloat16} & 16.01 & 3.31 & \textbf{2.51} & \textbf{1.32x} & 1.68x & Pass / Pass \\
    \code{Qwen/Qwen3-0.6B} & \code{float16} & 15.56 & 3.04 & \textbf{2.56} & \textbf{1.19x} & 1.29x & Pass / Pass \\
    \code{Qwen/Qwen3-0.6B} & \code{int4} & 40.41 & 4.51 & \textbf{3.42} & \textbf{1.32x} & 1.47x & Pass / Pass \\
    \code{Qwen/Qwen3.5-0.8B} & \code{bfloat16} & 60.64 & 8.38 & \textbf{7.24} & \textbf{1.16x} & 1.62x & Pass / Pass \\
    \code{Qwen/Qwen3.5-0.8B} & \code{float16} & 60.67 & 8.42 & \textbf{7.28} & \textbf{1.16x} & 1.54x & Pass / Pass \\
    \code{Qwen/Qwen3.5-0.8B} & \code{int4} & 88.66 & 10.14 & \textbf{7.98} & \textbf{1.27x} & 1.41x & Pass / Pass \\
    \code{Llama-3.2-3B-Instruct} & \code{bfloat16} & 13.56 & 8.89 & \textbf{8.36} & \textbf{1.06x} & 1.36x & Pass / Pass \\
    \code{Llama-3.2-3B-Instruct} & \code{float16} & 13.35 & 8.61 & \textbf{8.41} & \textbf{1.02x} & 1.41x & Pass / Pass \\
    \code{Llama-3.2-3B-Instruct} & \code{int4} & 110.12 & 11.57 & \textbf{9.18} & \textbf{1.26x} & 1.18x & Pass / Pass \\
    \code{Qwen/Qwen3-4B} & \code{bfloat16} & 21.07 & 11.41 & \textbf{10.74} & \textbf{1.06x} & 1.37x & Pass / Pass \\
    \code{Qwen/Qwen3-4B} & \code{float16} & 20.58 & 10.83 & \textbf{10.80} & \textbf{1.00x} & 1.34x & Pass / Pass \\
    \code{Qwen/Qwen3-4B} & \code{int4} & 138.17 & 14.43 & \textbf{11.33} & \textbf{1.27x} & 1.24x & Pass / Pass \\
    \code{Qwen/Qwen3-8B} & \code{int4} & 285.48 & 36.77 & \textbf{19.90} & \textbf{1.85x} & 1.46x & Pass / Pass \\
    \code{openai-community/gpt2} & \code{bfloat16} & 6.32 & 1.27 & \textbf{0.69} & \textbf{1.83x} & 2.11x & \textbf{Pass / Fail} \\
    \code{openai-community/gpt2} & \code{float16} & 6.21 & 1.18 & \textbf{0.70} & \textbf{1.69x} & \textbf{3.71x} & Pass / Pass \\
    \code{Llama-3.2-1B-Instruct} & \code{bfloat16} & 10.30 & 3.79 & \textbf{3.41} & \textbf{1.11x} & 1.28x & \textbf{Pass / Fail} \\
    \code{Llama-3.2-1B-Instruct} & \code{float16} & 10.27 & 3.64 & \textbf{3.42} & \textbf{1.06x} & 1.44x & Pass / Pass \\
    \code{torchvision/inception\_v3} & \code{bfloat16} & 4.56 & 2.22 & \textbf{1.45} & \textbf{1.53x} & 1.33x & Pass / Pass \\
    \code{torchvision/inception\_v3} & \code{float16} & 4.53 & 2.17 & \textbf{1.45} & \textbf{1.49x} & 1.50x & Pass / Pass \\
    \bottomrule
  \end{tabular}
\end{table}

\needspace{16\baselineskip}
\section{Probed Hardware Tables and 23-Format Quantization Registry}
\label{app:hw}

Tables~\ref{tab:app_hw} and~\ref{tab:app_quant_registry} document the probed device-table rows consumed by \code{blaze-tile-schedule} and the 23-format declarative quantization registry (\code{quant\_format\_registry.h}) driving \code{blaze\_tile.codec} synthesis.

\begin{table}[H]
  \centering
  \caption{Probed hardware specification rows driving neutral cost modeling and \code{blaze-tile-schedule}.}
  \label{tab:app_hw}
  \footnotesize
  \setlength{\tabcolsep}{4.5pt}
  \begin{tabularx}{\textwidth}{@{}l l l r r r Y l@{}}
    \toprule
    \textbf{Device} & \textbf{Row ID} & \textbf{Units / Wave} & \textbf{Read BW} & \textbf{F32} & \textbf{16-bit MMA} & \textbf{Low-Bit Matrix} & \textbf{Stream / Graph} \\
    \midrule
    NVIDIA HGX B200 & \code{sm\_100a} & 148 SMs, w32 & 6,832 GB/s & 71.5 TF & 2,194.5 TF & 4,390.9 FP8 / 8,795.4 FP4 & 2,236 / 628 ns \\
    NVIDIA HGX B300 & \code{sm\_103a} & 148 SMs, w32 & 6,658 GB/s & 73.8 TF & 2,276.8 TF & 4,553.4 FP8 / 9,115.2 FP4 & 2,795 / 506 ns \\
    RTX PRO 6000 BW & \code{sm\_120} & 188 SMs, w32 & 1,538 GB/s & 125.0 TF & 381.3 TF & FP8 \& block-scaled MMA & 1,500 / 600 ns \\
    NVIDIA RTX 4090 & \code{sm\_89} & 128 SMs, w32 & 958 GB/s & 84.3 TF & 176.0 TF & 352 TOPS INT8 / 293.1 FP8 & 1,170 / 511 ns \\
    AMD MI350X & \code{gfx950} & 256 CUs, w64 & 6,468 GB/s & 117.8 TF & 2,171.9 TF & 4,567.4 FP8 / 8,852.3 FP4 & 1,660 / 1,664 ns \\
    M4 Mac mini GPU & \code{apple9} & 10c, SIMD 32 & 112 GB/s & 3.98 TF & 3.59 TF f16 & 3.98 TF int8 proxy & 390 ns encoder \\
    M4 Mac mini SME & \code{m4.yaml} & 4P+6E, 512b & 102 GB/s & 2.33 TF & 2.29 TF & 4.67 TOPS INT8 & 1,600 ns OMP \\
    M4 Mac mini ANE & \code{apple-m4} & 16c, 2MB SRAM & 57 GB/s & --- & 10.46 TF sq & 1.61 TF proj / 20.3 TOPS & 85,000 ns floor \\
    Ryzen 7 7800X3D & \code{zen4.yaml} & 8c, AVX-512 & 62 GB/s & 1.12 TF & 2.27 TF & 4.48 TOPS VNNI & 1,050 ns OMP \\
    \bottomrule
  \end{tabularx}
\end{table}

\begin{table}[H]
  \centering
  \caption{The 23-format declarative quantization registry (\code{QuantFormatRow}) grouped by scale and data codec mechanisms (\code{bpw} = effective bits per weight).}
  \label{tab:app_quant_registry}
  \footnotesize
  \setlength{\tabcolsep}{4.5pt}
  \begin{tabularx}{\textwidth}{@{}l l l l r Y@{}}
    \toprule
    \textbf{Codec Family} & \textbf{\code{QuantScaleCodec}} & \textbf{\code{QuantDataCodec}} & \textbf{Layout} & \textbf{bpw} & \textbf{Registered \code{quant<F>} Formats (23 Total)} \\
    \midrule
    Binary level & \code{F16PosNeg} & \code{U1Seq} & Interleaved & 1.25 & \code{gemlite.b1} \\
    Codebook / grid & \code{K4DualNibble} / \code{SignWord} & \code{Grid8Signed} / \code{Grid4} & Interleaved & 2.31--3.06 & \code{gguf.iq2\_xs} (2.3125), \code{gguf.iq3\_xxs} (3.0625) \\
    GGUF K-quants & \code{K4Affine}, \code{K6Bit}, \code{K8Bit} & \code{U2}, \code{U4}, \code{U4H1}, \code{U6} & Interleaved & 2.63--6.56 & \code{gguf.q2k} (2.625), \code{gguf.q4k} (4.5), \code{gguf.q5k} (5.5), \code{gguf.q6k} (6.5625) \\
    Non-linear LUT & \code{K6Iq4xs}, \code{F16} & \code{Iq4nlPair} & Interleaved & 4.25--4.50 & \code{gguf.iq4\_xs} (4.25), \code{gguf.iq4\_nl} (4.5) \\
    Block-scaled FP4/8 & \code{E8M0}, \code{UE8M0}, \code{UE4M3*} & \code{E2M1*}, \code{F8E4M3} & Inter./Split & 4.25--8.25 & \code{gguf.mxfp4} (4.25, \code{PlaneSplit}), \code{gguf.nvfp4} (4.5), \code{fp.nvfp4} (4.5), \code{fp.mxfp8} (8.25) \\
    Single-level affine & \code{F16*}, \code{BF16Affine} & \code{U4}, \code{U4Seq}, \code{U4H1}, \code{I8} & Interleaved & 4.50--8.50 & \code{gguf.q4\_0}, \code{hqq.hqq4}, \code{mlx.affine4}, \code{mlx.affine4\_bf16} (4.5); \code{gguf.q4\_1} (5.0); \code{gguf.q5\_0} (5.5); \code{gguf.q5\_1} (6.0); \code{gguf.q8\_0} (8.5) \\
    Dense KV-cache & \code{F32Group} & \code{Lowbit4Dense}, \code{6Dense} & Plane tail & 5.00--7.00 & \code{kvc.tq4} (5.0), \code{kvc.tq6} (7.0) \\
    \bottomrule
  \end{tabularx}
\end{table}

\needspace{18\baselineskip}
\section{Verification Receipts, Soundness Bugs Caught, and Live Online Draft Training}
\label{app:verify}
\label{app:online_ad}

Tables~\ref{tab:lean_catalog}--\ref{tab:app_online_ad} list the 22-theorem Lean~4.36.0 rule catalog (paired with the Qwen3.5-9B verification record summary across backends), the 7 C++ compiler soundness bugs caught and fixed during Lean~4 formalization and 57-anchor correspondence auditing, and the 3-run online \code{-{}-autodiff} speculative decoding summary.

\begin{table}[H]
  \centering
  \caption{Lean~4.36.0 machine-checked rule catalog (22 rules, zero \code{sorry}, zero user-declared axioms, $4.1\,\text{s}$ clean \code{lake build}, $<0.5\,\text{s}$ cached, anchored to 57 hashed C++ blocks) and baseline Qwen3.5-9B \code{-{}-verify-cert} counts (CUDA: 1,304 dec / 230 pf = 814 \code{z3\_smt} + 720 \code{structural\_check}; ROCm: 1,303 / 230; Metal: 1,271 / 159; SME: 1,129 / 171; x86: 1,129 / 171; 0 failures).}
  \label{tab:lean_catalog}
  \footnotesize
  \setlength{\tabcolsep}{4.8pt}
  \begin{tabularx}{\textwidth}{@{}l l Y@{}}
    \toprule
    \textbf{Catalog ID} & \textbf{Lean~4 Theorem(s)} & \textbf{Machine-Checked Property} \\
    \midrule
    \code{LEAN-CODEC-Q4\_0} & \code{q4\_0\_walk\_eq\_elem}, \code{u16\_reassembly} & 32-elem split-half nibble walk in $[-8, 7]$ and 2-byte \code{u16} word reassembly \\
    \code{LEAN-CODEC-Q4\_1} & \code{q4\_1\_walk\_eq\_elem} & 32-elem unsigned split-half nibble walk matches element-wise decode \\
    \code{LEAN-CODEC-Q8\_0} & \code{q8\_0\_walk\_eq\_elem}, \code{u16\_reassembly} & 32-elem signed byte walk with \code{signExtend 32} and 2-byte \code{u16} word reassembly \\
    \code{LEAN-CODEC-Q4K} & \code{q4k\_pair\_words\_eq\_elem\_spec}, \code{pair\_walk} & 12-byte 6-bit scale/min SWAR unpack, $(pos, pos+32)$ pair walk, and \code{0x0f0f0f0f} mask \\
    \code{LEAN-CODEC-Q5K} & \code{q4k\_pair\_words\_eq\_elem\_spec}, \code{u4h1\_walk} & 12-byte 6-bit scale/min SWAR unpack and U4H1 4-bit \code{qs} + 5th-bit \code{qh} pair walk \\
    \code{LEAN-CODEC-Q6K} & \code{q6k\_pair\_walk}, \code{q6k\_swar\_walk\_signed} & $(pos, pos+64)$ bytewise \code{ql}/\code{qh} pair walk and SWAR quadrant pack in $[-32, 31]$ \\
    \code{LEAN-CODEC-MXFP4} & \code{mxfp4\_e2m1\_packed}, \code{split\_walk}, \code{e8m0} & \code{0xC8643210} doubled-E2M1 LUT, 32-elem split-half walk, and non-NaN E8M0 half-scale \\
    \code{LEAN-CODEC-TQ4} & \code{tq4\_dense\_walk\_eq\_elem} & 32-elem (4-word) TQ4 dense 4-bit KV-cache walk matches byte-nibble decode in $[-7, 8]$ \\
    \code{LEAN-CODEC-TQ6} & \code{tq6\_dense\_carry\_walk\_eq\_elem} & 32-elem (6-word) TQ6 cross-word carry walk with OOB non-interference in $[-31, 32]$ \\
    \code{CODEC-WORD-STEP-SWAR} & \code{codec\_word\_step\_swar\_sound} & Zero-borrow SWAR lane subtraction, 4-lane nibble pack, PTX \code{prmt.b32}+\code{lop3.b32} LUT16 \\
    \code{GEO-CTA-SWIZZLE-2D} & \code{cta\_swizzle\_2d\_bijection} & Parametric 2D strip CTA swizzle bijection on $[0, \text{gridM}) \times [0, \text{gridN})$ including tails \\
    \code{GEO-ASYNC-COL-CLAMP} & \code{async\_col\_clamp\_safe} & Dynamic \code{cp.async} 16B \code{srcSize} clamp in $[0, 16]$, zero OOB, and 16 on interior fast path \\
    \code{GEO-SPLIT-K-PARTITION} & \code{split\_k\_partition\_complete} & \code{splitK} chunk partition covers $[0, K)$ pairwise disjointly \\
    \code{GEO-WAVE-REDUCE-TREE} & \code{wave\_reduce\_xor\_tree\_complete} & Parametric $2^p$-lane XOR butterfly completeness (32 \& 64 lanes) + 5-round wave64 drop witness \\
    \code{GEO-RING-BUFFER-STAGE} & \code{ring\_buffer\_stage\_disjoint} & $S$-stage ($S \ge 2$) ring-buffer slot disjointness and \code{wait\_group} $(S - 2)$ non-aliasing \\
    \code{GEO-SMEM-XOR-SWIZZLE} & \code{smem\_xor\_swizzle\_clamped\_sound} & Shared-memory/LDS XOR bank-swizzle involution, $16/32\,\text{B}$ alignment, clamped $32/64\,\text{B}$ safety \\
    \code{GEO-MMA-FRAG-MAP} & \code{mma\_frag\_map\_bijection} & \code{m16n8k16} / TF32 \code{m16n8k8} C-fragment bijection $[0, 32) \times [0, 4) \leftrightarrow [0, 16) \times [0, 8)$ \\
    \code{NORM-FOLD-BOUNDED-DIV-REM} & \code{norm\_fold\_bounded\_div\_rem\_sound} & Bounded $(aB+b)/B$ \& mod cancellation, \code{Nat}/\code{Int} unit-divisor fold, 2D \code{view([M,N])} bijection \\
    \code{NORM-SPLIT-RANGE-GUARD} & \code{norm\_split\_range\_guard\_sound} & Range-guard $i < T$ loop-split reduction preservation, static guard polarities, disjoint writes \\
    \code{NORM-SPECULATE-COVERED-READ} & \code{norm\_speculate\_covered\_read\_sound} & Single- and two-arm covered \code{scf.if} read speculation to \code{arith.select} + OOB/neg-idx witnesses \\
    \code{RT-SPLIT-K} & \code{rt\_split\_k\_sound} & Multi-chunk exact associative sum over \code{splitK} partitions \\
    \code{RT-SAFE-ONLINE-MAX} & \code{rt\_safe\_online\_max\_sound} & Extended-integer \code{safeMax} rescaling eliminates $(-\infty)-(-\infty)$ \code{NaN} and bounds exponents $\le 0$ \\
    \bottomrule
  \end{tabularx}
\end{table}

\begin{table}[H]
  \centering
  \caption{Seven C++ compiler soundness bugs uncovered and fixed during Lean~4 formalization and 57-anchor correspondence auditing.}
  \label{tab:formal_bugs}
  \footnotesize
  \setlength{\tabcolsep}{4.8pt}
  \begin{tabularx}{\textwidth}{@{}l l Y Y@{}}
    \toprule
    \textbf{Rule / Anchor} & \textbf{Compiler Module} & \textbf{Soundness Defect Uncovered} & \textbf{How Caught \& Fix Applied} \\
    \midrule
    \code{LEAN-CODEC-TQ6} & \code{QuantCodecProgram.cpp} & Byte-192 / word-6 OOB read into \code{f32 scales[0]} at $g=7, t=31$ ($24\,\text{B}$ boundary) & Unconstrained \code{oobByte}/\code{oobWord} non-interference exposed tail read; added \code{hasNext} guards \\
    \code{RT-SAFE-ONLINE-MAX} & \code{TermGraph.cpp} & \code{mayBeNegInf} stripped \code{safe\_max} on loaded/parameter floats, permitting $(-\infty)-(-\infty)$ \code{NaN} & Precondition audit against Lean theorem; kept \code{mayBeNegInf} conservative for general floats \\
    \code{CODEC-WORD-STEP-SWAR} & \code{QuantCodecProgram.cpp} & \code{packByteLanes} confused bitmask bounds with max values and lacked shift/sub-tree lane isolation & Proof audit added exact inclusive max tracking (\code{maxToMask}), \code{shiftRange} slack, root-only bias sub \\
    \code{NORM-SPECULATE-COVERED-READ} & \code{PredicatedStoreToSelect} & \code{readEarlierOnEveryPath} omitted $\text{elem} \ge 0$ (\code{arr[-1]}) and \code{runsOnEveryTrip} omitted $\text{step} > 0$ & Covered-read proof exposed negative-index and non-positive-step gaps; enforced both guards \\
    \code{NORM-SPLIT-RANGE-GUARD} & \code{NormalizeNestsHelpers} & \code{splitRangeGuards} stripped narrowing \code{IndexCastOp} without width checks and skipped \code{else} root check & Split equivalence proof required bitwidth bound check and \code{else} passthrough array-root identity \\
    \code{NORM-FOLD-BOUNDED-DIV-REM} & \code{FusionGraphUtils.cpp} & \code{signedRangeOf}/\code{intRangeOfOp} ignored narrow integer widths (\code{i8}--\code{i32}) and assumed \code{remsi} $\ge 0$ & Signed \code{div}/\code{rem} audit propagated narrow bitwidths into \code{intRangeOfOp} and removed \code{remsi} shortcut \\
    \code{GEO-SMEM-XOR-SWIZZLE} & \code{PTXComposable.cpp} & Unconditional \code{\& 7} mask and non-power-of-2 strides corrupted row bits on $32/64\,\text{B}$ tiles & Clamped $\text{maxK} = \min(7, 2^{p-4}-1)$, skipped $\text{strideBytes} \le 16$, required power-of-2 row strides \\
    \bottomrule
  \end{tabularx}
\end{table}

\begin{table}[H]
  \centering
  \caption{Three replicated 22-turn sessions of live in-process \code{-{}-autodiff} speculative drafter training on Qwen3.5-9B (\code{Q4\_K\_M}, RTX~4090, pure-C++17 HTTP server, 100\% lossless greedy token parity).}
  \label{tab:app_online_ad}
  \footnotesize
  \setlength{\tabcolsep}{4.5pt}
  \begin{tabular}{@{}l r r r r r r r@{}}
    \toprule
    \textbf{Session} & \textbf{Standard (T1--3)} & \textbf{Cold Draft (T4--6)} & \textbf{Online AD (T18--22)} & \textbf{Peak Turn} & \textbf{Accept (Tail / Peak)} & \textbf{AD Steps} & \textbf{Final Loss} \\
    \midrule
    Run 1 (Fig.~\ref{fig:online_ad}b) & 136.4 tok/s (1.00x) & 88.8 tok/s (0.65x) & \textbf{363.2 tok/s (2.66x)} & 424.1 (\textbf{3.11x}) & 83.0\% / 95.0\% & 4,040 & 0.778 \\
    Run 2 & 147.3 tok/s (1.00x) & 95.1 tok/s (0.65x) & \textbf{429.4 tok/s (2.92x)} & 461.9 (\textbf{3.14x}) & 95.0\% / 100.0\% & 3,956 & 0.494 \\
    Run 3 & 145.7 tok/s (1.00x) & 94.9 tok/s (0.65x) & \textbf{382.4 tok/s (2.62x)} & 430.1 (\textbf{2.95x}) & 83.0\% / 96.0\% & 4,004 & 0.795 \\
    \bottomrule
  \end{tabular}
\end{table}
\twocolumn

\end{document}